\documentclass{aa}  

\usepackage{graphicx}
\usepackage{txfonts}   
\usepackage[colorlinks=true,
            linkcolor=blue,
            citecolor=blue,
            urlcolor=blue]{hyperref}

\usepackage{comment}

\usepackage{natbib}
\bibpunct{(}{)}{;}{a}{}{,}

\begin{document}

% -------------- %
% !-- Header --! %
% -------------- %

\title{A JWST--\textit{Gaia} Search for Cold Giants in Hot Rocks and Rocky Worlds}

\author{
    J. Wehrung-Montpezat\inst{1}\corrauth{jonas.wehrung@obspm.fr}
    \and A.-M. Lagrange\inst{1}
    \and A. Boccaletti\inst{1}
    \and S. N. Raymond\inst{2}
    \and P. Rubini\inst{3}
    \and F. Kiefer\inst{1}
    \and C. Wilkinson\inst{1}
    \and M. Mâlin\inst{1,4,5}
    \and F. Destriez\inst{1,6}
    \and C. Perrot\inst{1}
    \and N. Skaf\inst{7}
    \and M. Salama\inst{8}
}

\institute{
    LIRA, Université Paris Cité, Observatoire de Paris, Université PSL, Sorbonne Université, CY Cergy Paris Université, CNRS, 92190 Meudon, France
    \and Laboratoire d'Astrophysique de Bordeaux, CNRS and Université de Bordeaux, Allée Geoffroy St. Hilaire, F-33165 Pessac, France
    \and Pixyl, 5 av. du Grand Sablon, 38700 La Tronche, France
    \and Space Telescope Science Institute, 3700 San Martin Drive, Baltimore, MD 21218, USA
    \and Department of Physics \& Astronomy, Johns Hopkins University, 3400 N. Charles Street, Baltimore, MD 21218, USA
    \and Institut d'Astrophysique de Paris, CNRS, UMR 7095, Sorbonne Université, 98 bis boulevard Arago, 75014 Paris, France
    \and Institute for Astronomy, University of Hawai'i, 640 N. A'ohoku place, 96720 Hilo Hawai'i
    \and Department of Astronomy and Astrophysics, University of California, Santa Cruz, CA 95064, USA
    %\and Institut de Planétologie et d'Astrophysique de Grenoble, 414 Rue de la Piscine, 38400 Saint-Martin-d'Hères, France
    %\and Department of Astronomy and Astrophysics, University of California, Santa Cruz, 1156 High Street, Santa Cruz, CA 95064, USA
}

\abstract
% Context vvv
{
\textit{Gaia} Data Release 3 astrometry enables the indirect detection of unresolved companions through metrics such as the renormalized unit weight error (RUWE). However, astrometry leaves a fundamental degeneracy between companion mass and other orbital properties, in particular the semi-major axis. Complementary constraints from radial velocity surveys and high-contrast direct imaging are essential to break this degeneracy and distinguish stellar secondaries, brown dwarfs, and giant exoplanets. For systems hosting inner terrestrial worlds, characterizing massive outer companions is crucial for understanding their dynamical architectures, formation history, and volatile delivery pathways.
}
% Aims vvv
{
We search for massive outer companions around nearby M dwarfs hosting known terrestrial planets, using archival James Webb Space Telescope $15\,\mu\mathrm{m}$ non-coronagraphic imaging from the Hot Rocks and Rocky Worlds programs. By combining direct-imaging upper limits with \textit{Gaia} astrometry and radial velocities, we aim to partially break the mass--semi-major axis degeneracy, constraining the properties of outer companions in these benchmark systems.
}
% Methods vvv
{
We focus on the six M dwarfs from these programs whose \textit{Gaia} RUWE significantly rejects the single-star hypothesis. We develop a reference-star differential imaging and matched-filtering framework to derive flux upper limits at separations below $1\,\lambda/D$. Using substellar evolutionary grids, including models with low-temperature cloud physics, we convert them into mass upper limits. We then use a joint Markov chain Monte Carlo orbit fit combining \textit{Gaia} astrometry, radial velocities, and direct-imaging limits to derive posterior distributions for companion mass and orbital parameters.
}
% Results vvv
{
We show that Hot Rocks and Rocky Worlds data partially lift the mass--semi-major axis degeneracy, largely ruling out stellar solutions. We identify three substellar companions (around \mbox{\object{TOI-771}}, \mbox{\object{TOI-1468}}, and \mbox{\object{LHS 1140}}) and three likely substellar candidates (\mbox{\object{L 98-59}}, \mbox{\object{LHS 1478}}, and \mbox{\object{GJ 3473}}), constrain their masses and semi-major axes, and investigate the impact of the outer companion on the inner system for \mbox{\object{LHS 1140}}.
}
% Conclusion vvv
{}

% Keywords vvv

\maketitle
\nolinenumbers

% -------------------- %
% !-- Introduction --! %
% -------------------- %

\section{Introduction}
\label{sec:intro}

M dwarfs, the most common stars in the Galaxy \citep{reyle2021}, have emerged over the past decade as prime targets in the search for exoplanets \citep[e.g.,][]{proxima2016, trappist2017, twa7}. Numerous M dwarfs are now known to host small transiting rocky planets, several of them located within the habitable zone \citep{dressing2015}. A subset of these planets, moreover, lies below  the cosmic shoreline, making them plausible candidates for atmospheric retention \citep{zahnle2017, pass2025}. The planets located below or close to the cosmic shoreline are key targets for searching for evidence of atmospheres.

Dedicated James Webb Space Telescope (JWST) programs, including the General Observer (GO) Hot Rocks survey (Program ID 3730; PI: H. Diamond-Lowe) and the Director's Discretionary Time Rocky Worlds program\footnote{\url{https://rockyworlds.stsci.edu/}} (PIs: N. Espinoza \& H. Diamond-Lowe), have been designed to investigate these planets through secondary-eclipse photometry at $15\,\mu\mathrm{m}$ using the imager of the Mid-Infrared Instrument (MIRI; \citealp{wright2023, dicken2024}). In parallel, Hubble Space Telescope observations within the Rocky Worlds program are characterizing the host stars' ultraviolet emission, providing essential constraints for assessing atmospheric retention and interpreting the planets' locations relative to the cosmic shoreline \citep{zahnle2017}.

A complete understanding of these planetary systems, however, requires knowledge of their global architecture, particularly the presence or absence of massive outer companions. In the Solar System, Jupiter and Saturn strongly influenced the formation and dynamical evolution of the terrestrial planets and likely played a major role in the delivery of volatiles to the inner regions \citep[e.g.,][]{morbidelli2000, levison2003, raymond2006, walsh2011, raymond2017, obrien2018}. Detecting and characterizing outer giant planets and brown dwarfs orbiting M dwarfs with inner terrestrial planets is essential to constrain the formation pathways and dynamical histories of these systems and understand the broader context in which potentially habitable rocky planets emerge. 

While current statistical surveys indicate that M dwarfs host significantly fewer giant planets than solar-type stars \citep[e.g.,][]{carmenes71}, an increasing number of studies report detections of gas giant exoplanets and brown dwarfs around M dwarfs \citep[e.g.,][]{chauvin2004, delorme2013, bowler2015, twa7, flo2026}. The physical origin of these massive companions remains unclear, and their existence challenges standard core-accretion models \citep[e.g.,][]{boss2023}. When they are discovered on wide orbits, the distinction between bottom-up planet formation in a protoplanetary disk and top-down binary-like cloud fragmentation becomes ambiguous \citep[e.g.,][]{chauvin2004, todorov2010}. Characterizing these outer architectures is therefore essential not only for constraining volatile delivery but also for testing the formation pathways of the massive companions themselves.

The observing setup used for the Hot Rocks and Rocky Worlds secondary-eclipse photometry directly images the host stars and their immediate environments. As a result, these data can also be used to search for massive outer companions. A prior search using these observations was performed by \citet{li2026}. In this work, we combine \textit{Gaia} Data Release 3 (DR3) astrometry, radial velocity measurements, and the Hot Rocks and Rocky Worlds direct-imaging data, which we process with a novel framework probing angular separations below $1\,\lambda/D$. This combined approach identifies three substellar companions and three tentative candidates.

This paper is structured as follows. In Sect.~\ref{sec:data}, we present our target sample, the archival radial velocity data and the joint Markov chain Monte Carlo (MCMC) fitting framework combining astrometry, radial velocities and direct imaging constraints. Section~\ref{sec:methods} details the reduction of JWST/MIRI data and the method to extract upper limits on flux at small separations. We present the resulting constraints on candidate companions in Sect.~\ref{sec:results}. Section~\ref{sec:discussion} discusses implications for future JWST/MIRI observations, as well as formation mechanisms and dynamical impact on the inner systems, in particular for LHS 1140. Finally, we conclude and present perspectives for upcoming JWST observations and \textit{Gaia} DR4 in Sect.~\ref{sec:conclusion}.

% ------------ %
% !-- Data --! %
% ------------ %

\section{Observations and general method}
\label{sec:data}

\subsection{Target sample}
\label{sec:target_sample}

We investigate the presence of massive outer companions around targets from two JWST programs dedicated to characterizing transiting rocky exoplanets: the Hot Rocks \citep{hotrocks} and the Rocky Worlds \citep{rockyworlds} surveys. Specifically, we select targets for which the \textit{Gaia} DR3 renormalized unit weight error (RUWE) rejects the no-companion hypothesis at more than $2\sigma$ significance using \texttt{GaiaPMEX} \citep{gaiapmex2025}, yielding six science targets: \mbox{\object{L 98-59}}, \mbox{\object{LHS 1140}}, \mbox{\object{LHS 1478}}, \mbox{\object{TOI-1468}}, \mbox{\object{TOI-771}}, and \mbox{\object{GJ 3473}}. Below this $2\sigma$ threshold, the astrometry is consistent with a single star and provides no meaningful companion constraints. Our target sample serves as a self-referenced set of observations and is further supplemented by observations of \mbox{\object{LTT 3780}} (Hot Rocks), \mbox{\object{L 231-32}} (Hot Rocks), \mbox{\object{GJ 3929}} (Rocky Worlds), and \mbox{\object{TRAPPIST-1}} \citep{trappist2026}, which are used exclusively for point spread function (PSF) subtraction. The properties of all ten stars are summarized in Table~\ref{tab:targets}. The remaining three stars (\mbox{\object{HD 260655}}, \mbox{\object{GJ 357}}, and \mbox{\object{LTT 1445 A}}), observed in the SUB64 subarray mode, were excluded because of the insufficient quality of the reduced data and the limited field of view. A complete log of the JWST/MIRI observations used in this work is provided in Appendix~\ref{app:obs_table} (Table~\ref{tab:jwst-obs}).

\begin{table*}
\caption{Stellar and astrometric parameters of the observed science targets and PSF reference stars.}
\label{tab:targets}
\centering
\begin{tabular}{lccccccc}
\hline\hline
\noalign{\smallskip}
Target & Distance & Mass & Radius & Age & $\sigma_{\textit{Gaia}}$ & RUWE & Ref. \\
       & (pc)     & ($M_{\sun}$) & ($R_{\sun}$) & (Gyr) & & & \\
\noalign{\smallskip}\hline\noalign{\smallskip}
\object{GJ 3473}    & $27.36 \pm 0.04$ & $0.360 \pm 0.016$        & $0.364 \pm 0.012$        & ...              & 2.7 & 1.30 & 1 \\
\object{L 98-59}    & $10.608 \pm 0.003$ & $0.292 \pm 0.007$      & $0.316 \pm 0.006$        & $4.94 \pm 0.28$                  & 2.9 & 1.27 & 2 \\ 
\object{LHS 1140}   & $14.99 \pm 0.02$ & $0.184 \pm 0.004$        & $0.216 \pm 0.003$        & $>5$            & 4.4 & 1.53 & 3, 4 \\
\object{LHS 1478}   & $18.23 \pm 0.01$ & $0.236 \pm 0.012$        & $0.246 \pm 0.008$        & ...              & 2.26 & 1.26 & 5 \\ 
\object{TOI-1468}   & $24.74 \pm 0.05$ & $0.339 \pm 0.011$        & $0.344 \pm 0.005$        & ...              & 4.2 & 1.62 & 6 \\
\object{TOI-771}    & $25.28 \pm 0.03$ & $0.220^{+0.024}_{-0.023}$ & $0.242^{+0.012}_{-0.011}$ & $6.7^{+4.9}_{-4.8}$ & 3.5 & 1.28 & 7 \\
\noalign{\smallskip}\hline\noalign{\smallskip}
\object{LTT 3780}   & $21.98 \pm 0.04$ & $0.381^{+0.024}_{-0.034}$ & $0.380 \pm 0.012$        & $3.1^{+6.2}_{-1.0}$              & 1.9 & 1.24 & 8 \\ 
\object{L 231-32}   & $22.48 \pm 0.01$ & $0.386 \pm 0.008$        & $0.378 \pm 0.011$        & ...                               & 0.7 & 1.00 & 9 \\
\object{GJ 3929}    & $15.81 \pm 0.01$ & $0.313^{+0.027}_{-0.022}$ & $0.320 \pm 0.010$        & $7.1^{+4.1}_{-4.9}$              & 1.8 & 1.19 & 10 \\
\object{TRAPPIST-1} & $12.47 \pm 0.01$ & $0.090 \pm 0.002$        & $0.119 \pm 0.001$        & $7.6 \pm 2.2$                    & 1.2 & 1.05 & 11 \\
\noalign{\smallskip}\hline\noalign{\smallskip}
\end{tabular}
\tablefoot{
Stellar parameters were retrieved from the NASA Exoplanet Archive. The quantity $\sigma_{\textit{Gaia}}$ denotes the significance at which the \textit{Gaia} DR3 RUWE rejects the single-star hypothesis, as computed with \texttt{GaiaPMEX} \citep{gaiapmex2025}. The top six rows list the science targets ($\sigma_{\textit{Gaia}} > 2$), while the bottom four rows list stars with $\sigma_{\textit{Gaia}} < 2$ that are used exclusively as PSF references.
}
\tablebib{
(1)~\citet{kemmer2020};
(2)~\citet{cadieux2025};
(3)~\citet{edwards2021};
(4)~\citet{cadieux2024a};
(5)~\citet{soto2021};
(6)~\citet{chaturvedi2022};
(7)~\citet{mistry2024};
(8)~\citet{bonfanti2024};
(9)~\citet{vaneylen2021};
(10)~\citet{beard2022};
(11)~\citet{piaulet2025}.
}
\end{table*}

\subsection{Joint MCMC fitting framework}
\label{sec:general_overview}

To break the degeneracy between companion mass and semi-major axis inherent to \textit{Gaia} astrometry, we combine \textit{Gaia} DR3 RUWE measurements with archival radial velocity non-detections and JWST/MIRI direct-imaging upper limits in a joint Bayesian framework. To sample the posterior distribution of the mass and orbital parameters of a potential companion around each target, we use the MCMC framework described in \citet{emceefit_philipot2, emceefit_philipot1} and \citet{emceefit}. For each companion model, parameterized by its mass $m$, the system's age, and six orbital elements (semi-major axis $a$, inclination $i$, longitude of the ascending node $\Omega$, eccentricity $e$, time of periastron passage $\tau$, and argument of periastron $\omega$), we evaluate the \textit{Gaia} DR3 RUWE likelihood with \texttt{GaiaPMEX} and combine it with the radial-velocity non-detection probability and the JWST/MIRI direct-imaging constraint. Rather than using a continuous flux likelihood, we apply a binary $5\sigma$ rejection step function in flux space to remain conservative against falsely excluding companions due to non-Gaussian residual noise. Once the evolutionary-model flux-to-mass conversion uncertainties are propagated, this becomes a smooth survival probability in mass space (see Sect.~\ref{sec:mass_inv}). Furthermore, to avoid signal smearing from orbital motion between epochs, and because our orbital model evaluates the exact observation dates, we do not stack multiple visits of a given target into a single image, unlike \citet{li2026}. Instead, the $5\sigma$ flux upper-limit map from each MIRI epoch is applied independently at its corresponding date. If a proposed orbit places the companion inside the $0.2\arcsec$ inner working angle or outside the subarray field of view at a given epoch, that epoch leaves the companion unconstrained.

We adopt the following priors on the companion mass and orbital parameters: log-uniform priors on the mass $m \in [0.1 \, M_\mathrm{Jup}, M_\star]$ and semi-major axis $a \in [0.01, 70]\,\mathrm{au}$, an isotropic inclination prior $p(i) \propto \sin i$ over $[0, \pi/2]$, uniform priors on the parameters $\Omega,\omega,\tau$, and a uniform prior on the eccentricity $e \in [0, 0.9]$ to avoid numerical instabilities at extreme eccentricities. The inclination is restricted to $[0, \pi/2]$ rather than $[0, \pi]$ because none of our observables can distinguish prograde ($i < \pi/2$) from retrograde ($i > \pi/2$) orbital motion. For the system's age, we adopt a Gaussian prior truncated to $[1, 10]\,\mathrm{Gyr}$ for targets with literature age estimates (Table~\ref{tab:targets}), a uniform prior $\mathcal{U}(t_{\min}, 10)\,\mathrm{Gyr}$ when only a lower limit $t > t_{\min}$ is available, and $\mathcal{U}(1, 10)\,\mathrm{Gyr}$ otherwise.

We then marginalize the resulting joint posterior over all parameters other than $m$ and $a$ to obtain the two-dimensional posterior probability distribution in the $(m, a)$ plane, combining direct-imaging, radial-velocity, and astrometric constraints.

\subsection{Radial velocity data}
\label{sec:rv_data}

We use archival radial velocity (RV) time series obtained with HARPS \citep{harps} for \mbox{\object{L 98-59}} and \mbox{\object{LHS 1140}} and with ESPRESSO \citep{expresso} for \mbox{\object{TOI-771}}, retrieved via the Data and Analysis Center for Exoplanets,\footnote{\url{https://dace.unige.ch}} supplemented by CARMENES \citep{carmenes} RV measurements for \mbox{\object{LHS 1478}}, \mbox{\object{TOI-1468}}, and \mbox{\object{GJ 3473}}. The properties of these archival RV datasets are summarized in Table~\ref{tab:rv-obs}. To avoid fitting cross-instrument RV zero-point offsets, we restrict our analysis for each target to a single publicly available archival dataset from DACE or the CARMENES archive, rather than combining multi-instrument literature time series. Following \citet{flo2026} and using the method introduced by \citet{pymess}, which combines local power analysis (LPA) for orbital periods shorter than the RV time baseline with an RMS-based criterion at longer periods, we derive RV detection probabilities as a function of the companion's minimum mass $m\sin i$, semi-major axis $a$, and eccentricity $e$ (marginalized over $\tau$ and $\omega$), and incorporate the corresponding non-detection probabilities into the joint log-likelihood. We do not subtract the RV signals of known companions, which we treat as additional noise, potentially leading to conservative detection probabilities.

% --------------- %
% !-- Methods --! %
% --------------- %

\section{Analysis of the JWST observations}
\label{sec:methods}

\subsection{Data reduction}
\label{sec:data_reduction}

To reduce the JWST/MIRI $15\,\mu\mathrm{m}$ imaging observations of the selected targets and PSF reference stars, we apply reference-star differential imaging (RDI) techniques, supplemented by custom processing steps specific to the characteristics of the Hot Rocks and Rocky Worlds observations. The data are retrieved from the Mikulski Archive for Space Telescopes\footnote{\url{https://doi.org/10.17909/dsf2-8317}} at Stage~0 (uncalibrated files) and reprocessed to Stage~2 (calibrated integration-averaged files) using the official \texttt{jwst} pipeline \citep[version 2.0.1, CRDS context \texttt{jwst\_1535.pmap};][]{jwst_pipeline} for high-contrast imaging, which notably differs from the default time-series observation pipeline by flagging the initial groups of each integration affected by reset-induced nonlinearities.

From these calibrated Stage~2 images, we apply a series of preprocessing steps to mitigate background and detector systematics and to assemble an aligned library of reference PSFs for RDI. Because the Hot Rocks and Rocky Worlds datasets were acquired in time-series mode without dithering or dedicated background exposures, the target star remains fixed at the same position on the detector throughout each observation. This prevents a direct, independent measurement of the thermal background and detector noise. We therefore start by subtracting a spatially constant background estimate from each individual image. To avoid bias from the stellar PSF, this background is computed as the median flux of the $10\%$ of subarray pixels farthest from the star.

\begin{figure}
    \centering
    \includegraphics[width=1\linewidth]{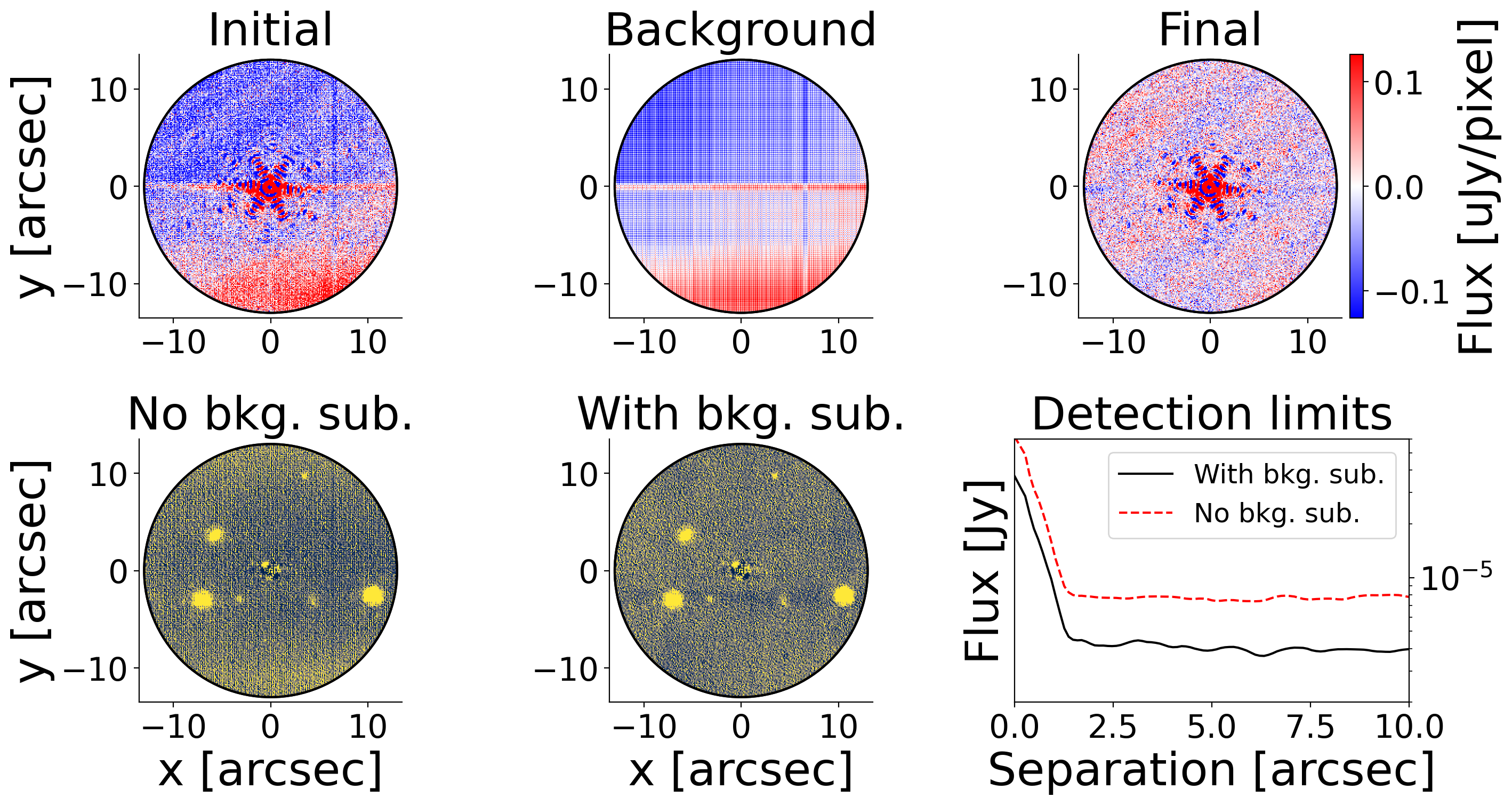}
    \caption{Mitigation of row- and column-wise instrumental features. Top row: the mitigation procedure, showing the initial image (left), the correction map (middle), and the corrected image (right). Bottom row: after PSF subtraction, residuals obtained without correction (left) and with the mitigation procedure applied (middle), and corresponding detection limits (right).}
    \label{fig:mediansub}
\end{figure}

To isolate and mitigate detector systematics prior to PSF subtraction, we temporarily subtract a synthetic PSF generated by \texttt{stpsf} \citep{stpsf}, aligned and scaled to the observed stellar PSF. This reveals instrumental features that would otherwise be hidden. As shown in Fig.~\ref{fig:mediansub}, these artifacts would propagate into the final residuals and degrade the achieved sensitivity if left unmitigated. We therefore develop an intermediate cleaning step: for each image, we fit and subtract a 2D first-degree polynomial to the residuals to remove large-scale spatial gradients in the thermal background \citep{dicken2024}. Next, to remove the row- and column-wise striping (grid-like pattern) introduced by the MIRI detector readout \citep{ressler2015}, we compute and subtract the median value of each pixel row, followed by the median of each pixel column. Finally, we add the synthetic PSF back into the cleaned image. In the background-limited region, this procedure reduces azimuthal noise by 20\% and, by eliminating large-scale background gradients, improves the detection limits by a factor of two (Fig.~\ref{fig:mediansub}).

We verified that this row- and column-wise median subtraction is robust against over-subtraction. Because a point-source PSF only spans a few pixels along any given row or column, which represents a negligible fraction of the 128-, 256-, or 512-pixel width of the MIRI subarrays, it does not significantly bias the median. Applying this cleaning step directly to a synthetic PSF confirms that the resulting flux attenuation is below 0.1\% across all subarrays.

For each target observation, we construct a library of reference PSFs from all observations of other stars acquired with the same subarray. Because different MIRI subarrays sample distinct regions of the full detector and the PSF morphology varies significantly with detector position, matching the subarray is required for accurate subtraction. We then align each reference image to the target observation to optimize the PSF subtraction. We determine the sub-pixel shift and relative flux scaling factor that minimize the squared sum of residuals between each reference and the target. This shift is applied using a third-order spline interpolation, but the relative flux scaling is ignored.

\subsection{Reference Differential Imaging}
\label{sec:rdi}

We evaluated several RDI algorithms using our reference library, and found that traditional approaches yielded suboptimal performance. Principal Component Analysis (PCA)-based techniques, such as Karhunen--Lo\`eve Image Processing (KLIP; \citealt{soummer2012}), were often affected by significant over-subtraction and did not always adequately suppress residual speckles. While fitting an optimal linear combination of reference images proved less susceptible to over-subtraction, it provided no meaningful improvement in speckle removal. Consequently, rather than fitting a target-optimized linear combination of references, we normalize each aligned reference PSF with its measured flux and compute the mean across the library before scaling the resulting master PSF to the target. Because the relative weighting of the references is fixed independently of the target observation, this scheme prevents the algorithm from selectively up-weighting a reference with a matching localized speckle or off-axis feature that could absorb a genuine companion signal (leaving only the global alignment and flux-scaling attenuation accounted for in Appendix~\ref{app:alignement}).

\subsection{Signal-to-noise ratio definition and detection limits}
\label{sec:snr}

While the exact statistical calibration of the signal-to-noise ratio has little practical impact when characterizing an unambiguous, high-significance detection, it becomes critical when deriving upper limits from non-detections. In an MCMC framework, companion mass exclusions depend directly on the tail behavior of the residual noise, requiring a rigorous definition of detection thresholds.

\subsubsection{Small-sample statistics}
\label{sec:sss}

Let $S$ be a detection test statistic, defined as a linear transformation of the residuals (e.g., convolution with an aperture, a Gaussian kernel, or a synthetic PSF). By construction, under the null hypothesis $H_0$ (i.e., in the absence of a companion), $S$ is a zero-mean random variable with variance $\sigma_S^2$, and is normally distributed provided that the residuals are themselves normally distributed. The signal-to-noise ratio ($S/N$) is defined as $S/\sigma_S$, and a threshold of $S/\sigma_S>5$ is commonly accepted as a confident rejection of the null hypothesis and a statistically significant detection.

The main challenge lies in accurately estimating $\sigma_S$. Because the astrophysical scene is centered on the host star, the noise is expected to exhibit radial symmetry, $\sigma_S = \sigma_S(r)$, and is therefore traditionally estimated using the azimuthal standard deviation of $S$. This approach was adopted by other analyses of JWST/MIRI non-coronagraphic imaging data \citep{rubin2025, li2026}. However, as demonstrated by \citet{mawet2014}, at small angular separations, the effective number of independent resolution elements is significantly lower than the number of pixels due to the convolution kernel. Consequently, detection limits must be scaled up by a separation-dependent penalty factor.

At small separations, the small-sample statistics penalty raises the direct-imaging upper limits by a large factor. As a result, they no longer reach the mass and semi-major axis region favored by \textit{Gaia} astrometry, and the JWST observations cannot constrain the astrometric solutions. To circumvent this limitation, we modify our estimation method for $\sigma_S$. Rather than measuring the empirical variance directly on the convolved signal map, we measure the noise variance in the unconvolved residual map and analytically propagate it through the convolution kernel. By doing so, we base our noise estimation on a large number of independent pixels rather than a small number of effective convolved elements. As shown in Table~\ref{tab:sss}, estimating the noise from unconvolved pixels yields much lower penalty factors than estimating it directly on the convolved signal map.

\begin{table}
\caption{Small-sample statistics multiplicative factors for $5\sigma$ detection limits.}
\label{tab:sss}
\centering
\begin{tabular}{cccc}
\hline\hline\noalign{\smallskip}
Separation & \multicolumn{1}{c}{Signal-based} & Pixel-based & Pixel-based \\
(arcsec)   & \multicolumn{1}{c}{ } & (no sym.) & (with sym.) \\
\noalign{\smallskip}\hline\noalign{\smallskip}
0.3 & 45.4 & 1.09 & 1.20 \\
0.5 &  \phantom{0}5.9 & 1.07 & 1.16 \\
1.0 &  \phantom{0}2.0 & 1.03 & 1.06 \\
2.0 &  \phantom{0}1.4 & 1.01 & 1.02 \\
\noalign{\smallskip}\hline
\end{tabular}
\tablefoot{Penalty factors required to achieve a false-alarm probability equivalent to a one-sided $5\sigma$ Gaussian threshold ($\mathrm{FAP} \approx 2.87 \times 10^{-7}$) for MIRI F1500W, for a variance estimated from the convolved signal map following \citet{mawet2014} (\textit{signal-based}), from a pixel map (\textit{pixel-based, no sym.}) and from a symmetric pixel map (\textit{pixel-based, with sym.}).}
\end{table}

However, uncertainty propagation from the pixel residuals to the convolved signal map requires knowledge of the correlation between neighboring pixels. The statistical framework that we developed assumes that they are statistically independent. Therefore, the two main mechanisms that introduce inter-pixel correlations, namely residual speckle noise and the brighter-fatter effect (BFE), must be mitigated (Sect.~\ref{sec:mitigation}, Appendix~\ref{app:symmetry}). In particular, our speckle-mitigation step, which consists of adding a $180^\circ$-rotated copy of the residuals to themselves, halves the number of independent pixels and yields a slightly inflated small-sample statistics factor, as shown in Table~\ref{tab:sss}.

\subsubsection{Matched filter theory}
\label{sec:matched_filter}

We quantify the presence of point-like sources in the residual map using a matched-filter (PSF-weighted) estimator. With $N$ the number of pixels, let $\vec{x}\in\mathbb{R}^N$ denote the residual image, modeled as
\begin{equation}
\vec{x}=A\,\vec{p}+\vec{n},
\label{ap+n}
\end{equation}
where $A$ is the source flux, $\vec{p}$ is the instrumental PSF template normalized to unit sum, and $\vec{n}$ is the residual noise. We assume that the noise is Gaussian, zero-mean, and uncorrelated from pixel to pixel; in the most general case, the noise covariance is taken to be diagonal, $\vec{\Sigma}=\mathrm{diag}(\sigma_1^2,\dots,\sigma_{N}^2)$. Following standard practice in high-contrast imaging, we further assume that the pixel noise is azimuthally symmetric, such that $\sigma = \sigma(r)$ depends only on the radial separation $r$ from the star, and estimate it as the sample standard deviation of pixels in concentric, 1-pixel-wide annuli.

To optimize sensitivity to point sources, we cross-correlate the residuals with a spatial detection kernel $k$ (e.g., an aperture, Gaussian, or PSF) while down-weighting noisier pixels via an inverse-weight map $v$ (both specified in Sect. 3.3.3):
\begin{equation}
    \vec{\hat{S}} = \vec{k} \star \frac{\vec{x}}{\vec{v}}
    \label{eq:signal}
\end{equation}
where $\star$ denotes the cross-correlation operator. Divisions, multiplications and squares of images and kernels denote pixel-wise operations. The noise map $\vec{\sigma_S}$ then corresponds to:
\begin{equation}
    \vec{\sigma_S}^2 = \vec{k}^2 \star \frac{\vec{\sigma}^2}{\vec{v}^2}
    \label{eq:sigma_s}
\end{equation}
where $\vec{\sigma}$ is the noise per pixel. The signal-to-noise ratio estimator is then defined as:
\begin{equation}
    \vec{S}/\vec{N} = \frac{\vec{\hat{S}}}{\vec{\sigma_S}} = \frac{
        \vec{k} \star \frac{\vec{x}}{\vec{v}}
    }{
        \sqrt{
            \vec{k}^2 \star \frac{\vec{\sigma}^2}{\vec{v}^2}
        }
    }
    \label{eq:snr_ideal}
\end{equation}

Under these assumptions, $S/N \sim \mathcal{N}(0,1)$. In practice, the unknown true pixel noise $\vec{\sigma}$ is replaced by the annular sample standard deviation $\hat{\vec{\sigma}}$, yielding $\hat{\vec{\sigma}}_S$ from Eq. \ref{eq:sigma_s} and:
\begin{equation}
    \vec{S}/\vec{N} = \frac{\vec{\hat{S}}}{\vec{\hat{\sigma}}_S} = \frac{
        \vec{k} \star \frac{\vec{x}}{\vec{v}}
    }{
        \sqrt{
            \vec{k}^2 \star \frac{\vec{\hat{\sigma}}^2}{\vec{v}^2}
        }
    }
\end{equation}

Because $\vec{\hat{\sigma}}_S$ is estimated empirically from masks containing a finite number of pixels, the $S/N$ no longer follows a Gaussian distribution, but a Student's t-distribution. We take into account the heavier tails of a Student's t-distribution, but unlike \citet{mawet2014}, since we estimate $\sigma_S$ from pixels and not convolved elements, the small-sample statistics correction at $5 \sigma$ is significantly less severe, as shown in Table~\ref{tab:sss}. The mathematical derivation of the applied correction is detailed in Appendix~\ref{app:small-sample}.

\subsubsection{Upper flux limits}
\label{sec:upper_lims}

When combining astrometric and radial velocity data with direct imaging, we use the direct-imaging data as a hard cut in flux space, setting the threshold at $N_\sigma = 5$. To translate the dimensionless $\vec{S}/\vec{N}$ map into physical flux upper limits, we determine the flux scale $\vec{A}_{1\sigma}$ corresponding to a $1\sigma$ signal in the matched filter, and combine this flux scale with the measured $\vec{S}/\vec{N}$ to obtain a physically meaningful Bayesian upper limit. Specifically, $\vec{A}_{1\sigma}$ corresponds to the companion flux $A$ in Eq.~\ref{ap+n} that yields $S/N = 1$:
\begin{equation}
    \vec{A}_{1\sigma} = \frac{
        \sqrt{\vec{k}^2 \star \frac{\vec{\hat{\sigma}}^2}{\vec{v}^2}}
    }{
        (\vec{k}\vec{p}) \star \frac{1}{\vec{v}}
    }
\end{equation}
where $\vec{p}$ is the unit-flux PSF. The frequentist $N_\sigma$ upper limit on the true flux can then be obtained as:
\begin{equation}
    \vec{F}_{N_\sigma,\mathrm{f}}^{\mathrm{UL}} = \vec{A}_{1\sigma} \left[
        \vec{S}/\vec{N} + F^{-1}_{t_\nu}(\Phi(N_\sigma))
    \right] \approx \vec{A}_{1\sigma} \left[\vec{S}/\vec{N} + N_\sigma \right]
    \label{eq:upper_limit}
\end{equation}
with the approximation being valid in regions where small-sample statistics are negligible. Here, $\Phi$ denotes the standard normal cumulative distribution function, $F^{-1}_{t_\nu}$ is the quantile function of the Student's t-distribution, and $\nu$ is derived in Appendix~\ref{app:small-sample}. By replacing $\vec{S}/\vec{N}$ by zero, one obtains the definition of the detection limit.

However, negative $S/N$ fluctuations can yield unphysical negative upper flux limits in Eq.~\ref{eq:upper_limit}. Following \citet{ruffio2018}, we therefore impose a uniform positivity prior on the companion flux ($F \ge 0$), yielding the Bayesian upper limit:
\begin{equation}
    \vec{F}_{N_\sigma, \mathrm{b}}^{\mathrm{UL}} = \vec{A}_{1\sigma} \left[
        \vec{S}/\vec{N} - F^{-1}_{t_\nu}\Big(F_{t_\nu}(\vec{S}/\vec{N})\,\Phi(-N_\sigma) \Big)
    \right].
    \label{eq:upper_limit_bayes}
\end{equation}

Matched-filter theory dictates that the optimal kernel $k$ is the companion PSF (generated with \texttt{stpsf}) and the optimal inverse weight is the true pixel variance $\vec{\sigma}^2$, which we do not know. Because using the empirical variance $v = \hat{\sigma}^2$ distorts the $S/N$ distribution, we instead use $\vec{v} = (F_\star \vec{p} + b)^2$ with $p$ a synthetic PSF, $F_\star$ the measured stellar flux and $b$ the background flux level per pixel. This corresponds to assuming that the noise level is proportional to the incoming flux. Compared to a flat $v=1$, this choice improves detection limits by a factor of 2 at small separations by down-weighting the innermost, noisy pixels. The inverse weight map is independent of the azimuthal noise estimation and robust to the presence of a companion, whose flux is effectively negligible compared to the stellar flux.

Finally, upper flux limits derived with Eq.~\ref{eq:upper_limit_bayes} need to be corrected for potential attenuation of the companion's PSF during the data reduction. In our analysis, there are two steps where attenuation can occur: the fit of the alignment of the reference stars on the target and the fit of the scaling factor applied to the reference before subtracting it. This is accounted for by dividing upper flux limits by the throughput derived in Eq.~\ref{eq:app:throughput_2d}.

\subsection{Mitigation of speckle noise and residual BFE}
\label{sec:mitigation}

Our statistical framework relies on the assumption that residual pixels are uncorrelated. In practice, however, residual speckles introduce significant spatial correlations near the star. We find that adding a $180^{\circ}$-rotated copy of the residuals to themselves effectively cancels these residual speckles, as detailed in Appendix~\ref{app:symmetry}. While summing the image with its rotated counterpart increases the uncorrelated background noise by a factor of $\sqrt{2}$, this penalty at wide separations is an acceptable trade-off: our joint analysis is driven by the inner regions ($<1\arcsec$) where \textit{Gaia} astrometry is sensitive and where speckle suppression is strictly necessary. Furthermore, this symmetrization halves the number of independent pixels within each annulus and introduces a unit correlation ($\rho = 1$) between centrally symmetric pixels, which contributes an additional covariance term to Eq.~\ref{eq:sigma_s} when the convolution kernel overlaps the central region:

\begin{equation}
    \sigma_{S, \mathrm{sym}}^2(\vec{r}) = \sigma_S^2(\vec{r}) + \sigma^2_{S,\mathrm{corr}}(\vec{r})
 \end{equation}
with
\begin{equation}
    \sigma^2_{S,\mathrm{corr}}(\vec{r}) = \sum_{\vec{u}\neq 0} k(\vec{r}+\vec{u})k(\vec{r}-\vec{u}) \frac{\sigma^2(\vec{u})}{v^2(\vec{u})}
\end{equation}
where $\vec{r}$ and $\vec{u}$ denote pixel coordinates, assuming that $k$ and $v$ are $180^\circ$ symmetric. Physically, $\sigma^2_{S,\mathrm{corr}}(\vec{r})$ accounts for symmetric pixel pairs $(u, -u)$ falling simultaneously inside the kernel. It vanishes far from the star, where $k(r+u)$ and $k(r-u)$ no longer overlap.

The BFE can additionally introduce inter-pixel correlations within the PSF core. To mitigate this effect, we truncate the integration ramps within the \texttt{jwst} pipeline \citep{jwst_pipeline}. The number of groups to discard is determined directly from the ramp data by minimizing the unconvolved pixel-level residuals below $0.4\arcsec$; because the BFE is directly tied to the saturation level of the MIRI detector, the number of retained groups is roughly inversely proportional to the stellar flux. Crucially, because the BFE manifests as a localized, ring-like artifact at the single-pixel scale, whereas a planetary PSF spans several pixels ($\approx 5$~pixels in FWHM at $15\,\mu\mathrm{m}$), optimizing the ramp truncation on these high-spatial-frequency core residuals carries no risk of attenuating a genuine companion signal.

\subsection{Empirical corrections and validation}
\label{sec:validation}

While our estimation of $S/N$ relies on the assumption of uncorrelated pixel noise, residual maps exhibit large-scale structures in the background-dominated region. We thus introduce an empirical global scaling factor $\gamma$ to our noise estimation $\vec{\hat{\sigma}}_S$. $\gamma$ is determined by minimizing the discrepancy between the empirical $S/N$ distribution and a zero-mean unit Gaussian over the interval $\left[ -3, 3 \right]$. Across our reductions, this roughly corresponds to a $10\%$ correction, yielding 10\% higher upper limits. This step does not suffer from small-sample statistics, as $\gamma$ is constrained using the full detector field rather than from a small azimuthal mask.

The statistical validity of the framework can be verified in two ways. First, we check that the $S/N$ estimator, in the absence of sources, follows a standard normal distribution at all separations. For a given $S/N$ map, because of the limited number of pixels at small separations, where statistical accuracy is most critical, we lack sufficient samples to reliably evaluate the empirical distribution. We therefore aggregate the $S/N$ values across all processed observations within given radial separation bins, and find that the $S/N$ distribution is consistent with a zero-mean unit-variance normal distribution.

\begin{figure}
    \centering
    \includegraphics[width=1\linewidth]{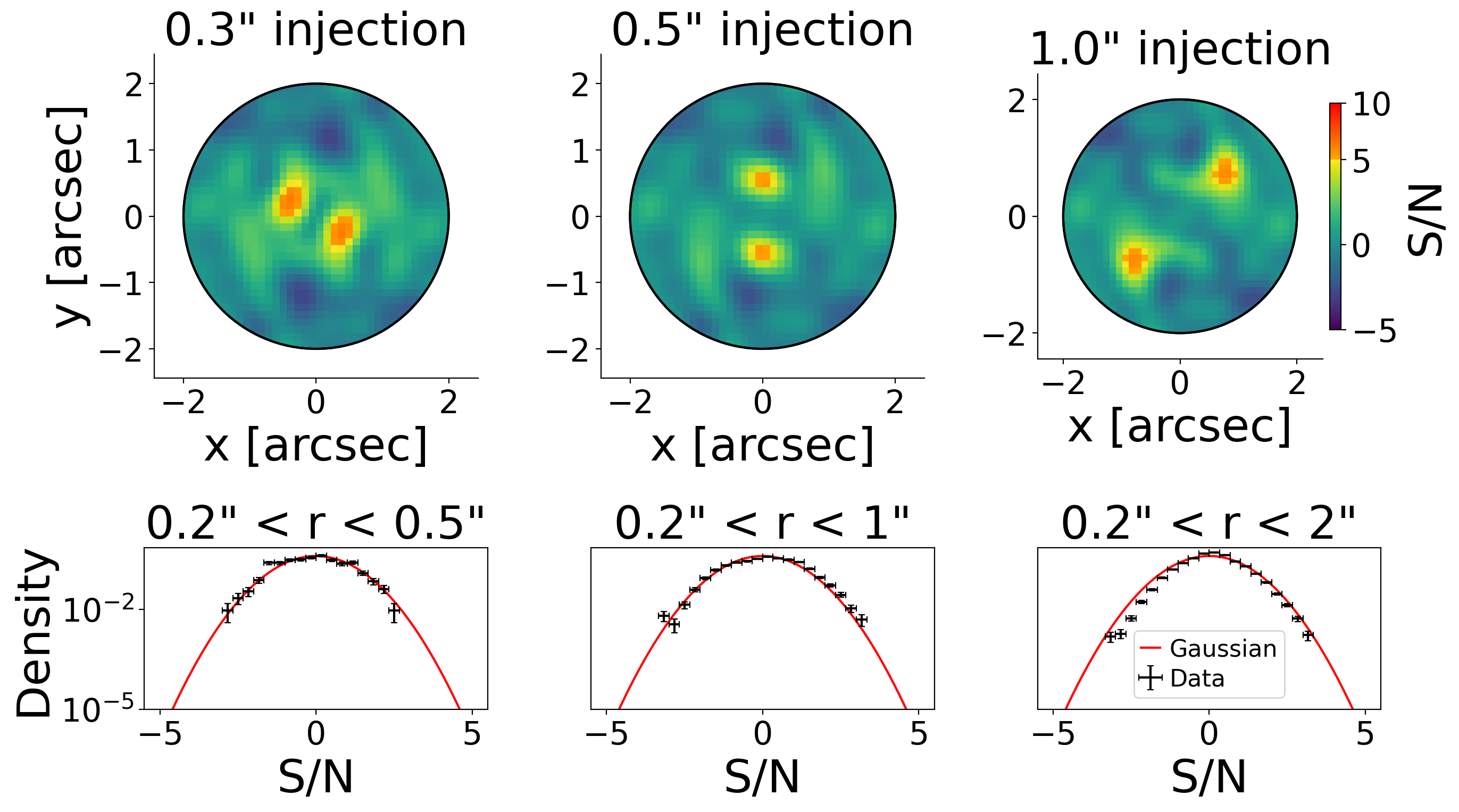}
    \caption{Injection tests and empirical distributions of $S/N$, corrected for small-sample statistics. \textit{Top row}: injection in one of the LHS 1140 observations of $5\,\mathrm{Gyr}$, $9.4$, $5.5$ and $4.1\,M_\mathrm{Jup}$ synthetic companions at $0.3\arcsec$, $0.5\arcsec$ and $1.0\arcsec$, with recovered $S/N$ of $5.4$, $5.4$ and $5.1$. Injected companions appear on both sides of the star because of the symmetrization step (see Sect.~\ref{sec:mitigation}). \textit{Bottom row}: distribution of $S/N$ in regions of different separations, compared to a Gaussian distribution.}
    \label{fig:snr-inj-n-dist}
\end{figure}

Second, we validate our detection capabilities via injection and recovery of synthetic companions, at various separations and angular positions. Figure~\ref{fig:snr-inj-n-dist} displays the distribution of $S/N$ and injection-recovery examples at small separations. Recovered $S/N$ are consistent with the expected $5 \pm 1$. At the smallest separation ($0.3\arcsec$), the recovered $S/N$ peak is shifted slightly outward relative to the injected position. This occurs because reference flux scaling disproportionately attenuates and distorts the innermost side of the companion PSF (see Fig.~\ref{fig:app:altpsf}).

\subsection{Flux to mass estimates}
\label{sec:mass_inv}

Combining JWST direct imaging data (measured in flux units) with astrometric constraints (probing dynamical masses) requires evolutionary models to relate these observables as a function of system age. Given the mature ages of our target systems and the low companion masses probed by our sensitivity limits, evolutionary models suitable for this analysis must remain accurate down to very low intrinsic temperatures and incorporate cloud physics, as in these low-temperature regimes, clouds might affect the outgoing planetary flux and planetary cooling via thermal blanketing.

For flux-to-mass inversions, we primarily rely on the evolutionary grid of \citet{wilkinson2026}, an atmosphere-interior model based on Exo-REM \citep{charnay2018, blain2021, exorem} that incorporates $\mathrm{Fe}$, $\mathrm{Mg_2SiO_4}$, $\mathrm{H_2O}$, $\mathrm{NH_3}$ and $\mathrm{NH_4SH}$ clouds down to $100\, \mathrm{K}$. We propagate the flux-to-mass conversion uncertainties (usually around $10\%$), which arise from convergence scatter in the underlying radiative-convective models and grid-interpolation residuals, into the MCMC analysis. Specifically, we represent each converted mass upper limit $m_{\mathrm{lim}}$ as an asymmetric Gaussian distribution defined by its median and 16th/84th percentiles, and evaluate the direct-imaging likelihood for a proposed companion mass $m$ as $P(m_{\mathrm{lim}} > m)$.

\citet{wilkinson2026} does not take deuterium burning into account. However, for systems with ages beyond $1\,\mathrm{Gyr}$, the transient deuterium-burning phase is negligible \citep{deuterium}. Outside of the range of validity of \citet{wilkinson2026} (for masses above $50\,M_\mathrm{Jup}$), we switch to ATMO \citep{atmo} and BHAC \citep{bhac} evolutionary grids.

% --------------- %
% !-- Results --! %
% --------------- %

\section{Results}
\label{sec:results}

\subsection{JWST/MIRI direct-imaging sensitivity and upper limits}
\label{sec:res_detlims}

\begin{figure}
    \centering
    \includegraphics[width=\hsize]{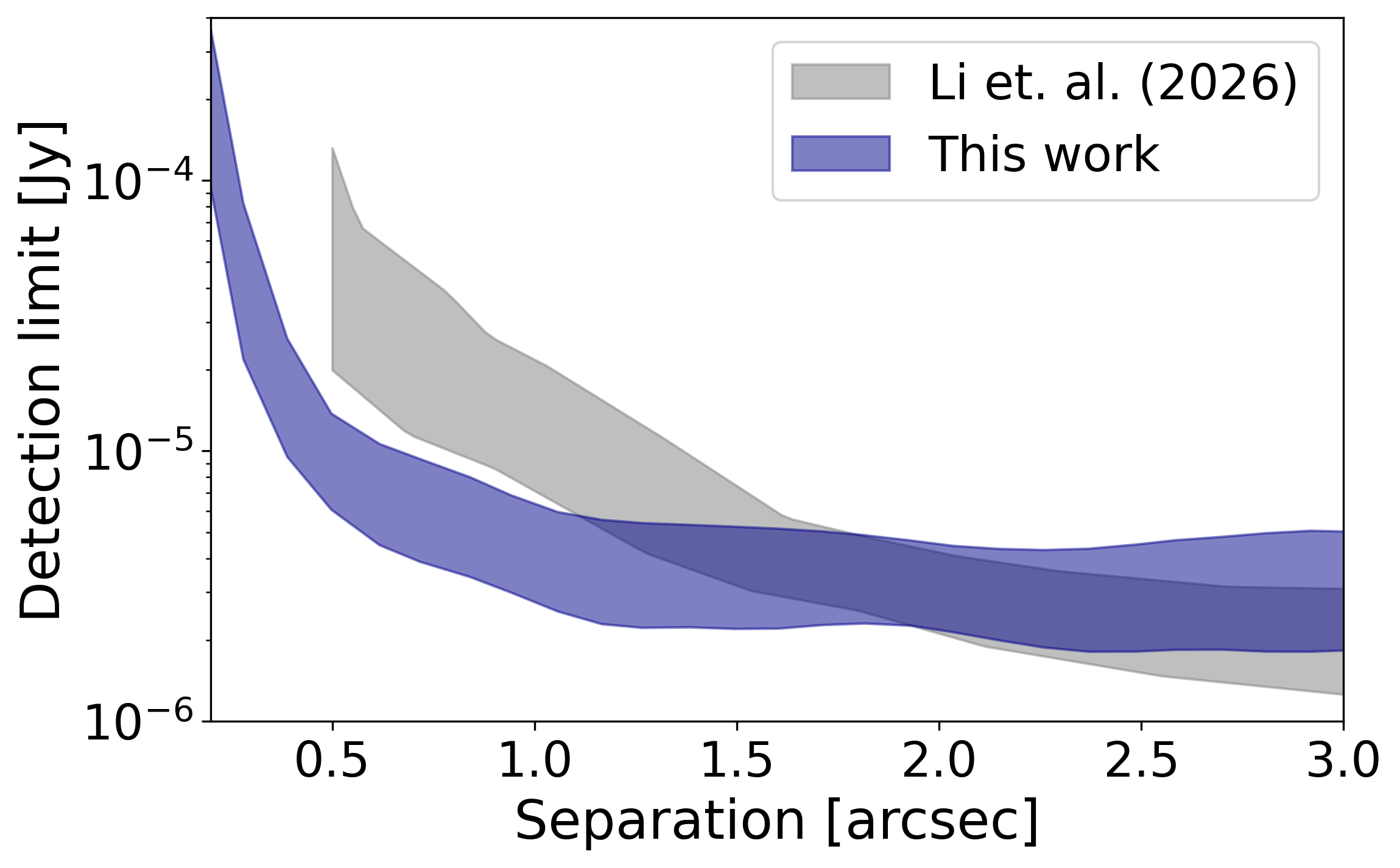}
    \caption{Comparison of the $5\sigma$ JWST/MIRI F1500W flux detection limits between \citet{li2026} and this work for the targets observed in the SUB256 subarray. The shaded regions span the range between the minimum and maximum detection limits across the targets.}
    \label{fig:comp2li}
\end{figure}

\begin{figure}
    \centering
    \includegraphics[width=1\linewidth]{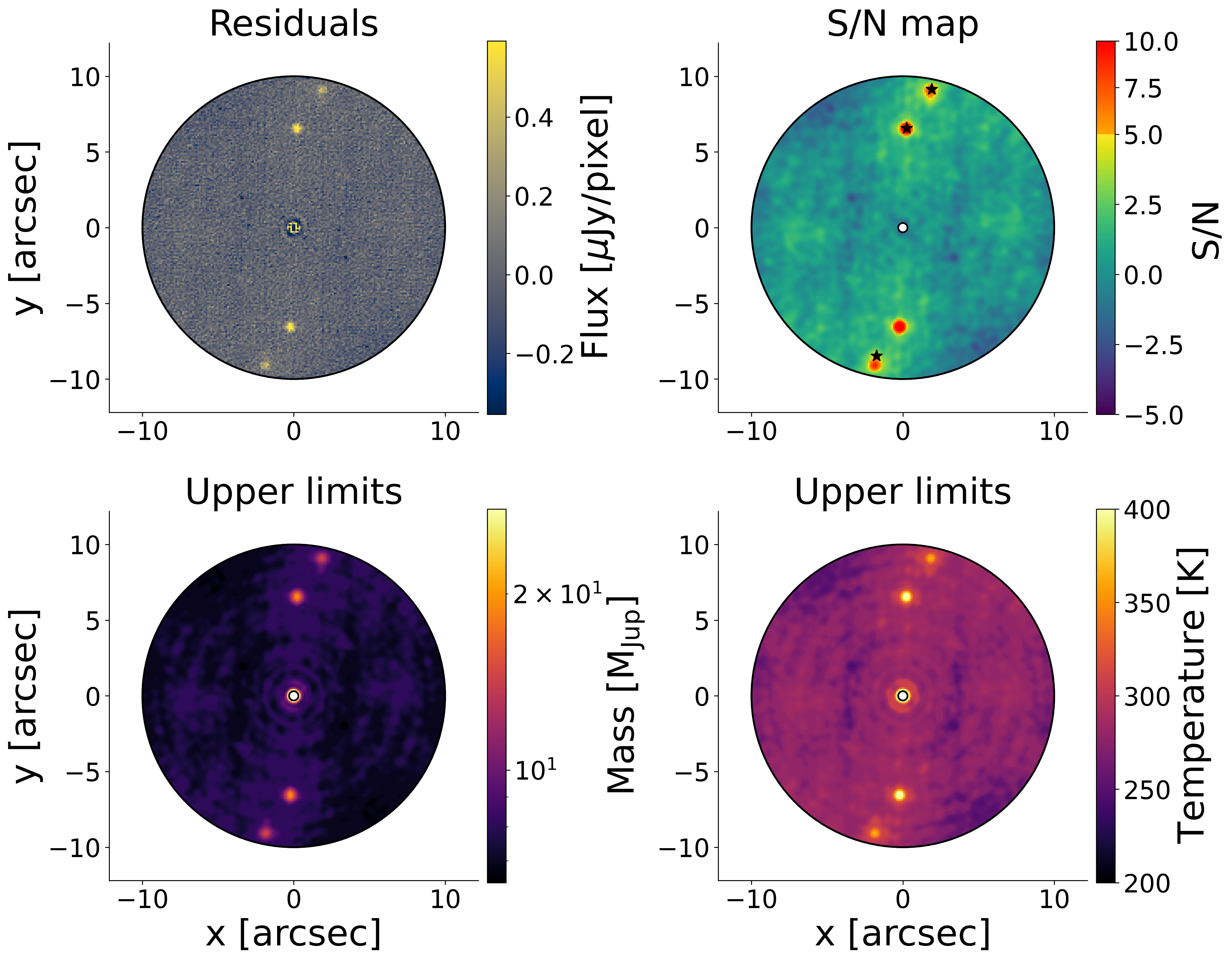}
    \caption{Residual analysis for \mbox{\object{TOI-771}}. \textit{Top left}: RDI residual map; the $180^\circ$ symmetry is a consequence of the speckle-mitigation step. \textit{Top right}: $S/N$ map with known \textit{Gaia} DR3 background sources over-plotted. Because of the $180^\circ$ symmetrization, each background source also produces an unmarked mirror counterpart opposite the host star. The central masked region marks the $0.2\arcsec$ inner working angle below which the analysis is not applied. \textit{Bottom row}: $5\sigma$ companion flux upper-limit map converted to mass and temperature assuming an age of $5\,\mathrm{Gyr}$.}
    \label{fig:toi771}
\end{figure}

We find no new point-source candidates around any of our targets, even when averaging multiple exposures: in the background-limited region, sources were already vetted by \citet{li2026} for five of our six targets, while for \mbox{\object{TOI-771}} the detected sources match known \textit{Gaia} DR3 background stars (see Fig.~\ref{fig:toi771}). Our reduction probes the JWST/MIRI $15\,\mu\mathrm{m}$ observations down to an inner working angle of $0.2\arcsec$ (projected separations of $2.1\text{--}5.5\,\mathrm{au}$ across our sample), achieving $5\sigma$ contrasts of $(1\text{--}3)\times 10^{-2}$ at $0.2\arcsec$ and $\sim 10^{-3}$ at $0.5\arcsec$. Reaching separations below $0.5\arcsec$ is essential for our joint analysis, as this is the regime where the direct-imaging limits constrain the \textit{Gaia} astrometric solutions for most of our targets. Compared to \citet{li2026} (Fig.~\ref{fig:comp2li}), our framework improves the $5\sigma$ flux sensitivity between $0.5\arcsec$ and $2\arcsec$, achieving a factor of 3--6 gain at $0.5\arcsec$, while extending the inner working angle below their $0.5\arcsec$ limit. At wider separations ($>2\arcsec$), however, our analysis is sub-optimal because the speckle-mitigation step increases the background noise level and individual visits are not stacked. Finally, using the \citet{wilkinson2026} evolutionary models, our flux-to-mass conversion extends down to $0.3\,M_\mathrm{Jup}$ at the lowest ages considered ($1\,\mathrm{Gyr}$).

Figure~\ref{fig:toi771} shows the residuals and $S/N$ map for \mbox{\object{TOI-771}}, a target from the Rocky Worlds dataset, as well as the resulting upper limits, converted from flux to mass and temperature assuming a system age of $5\,\mathrm{Gyr}$. Unlike 1D detection limits, which assume $S/N = 0$ and reflect only the noise level, these upper-limit maps directly account for the underlying $S/N$ (Eq.~\ref{eq:upper_limit_bayes}).

When expressed in flux, the achieved sensitivity is roughly the same for all systems (see Fig.~\ref{fig:comp2li}), but it strongly depends on distance once converted to mass. For instance, assuming an age of $5\,\mathrm{Gyr}$, a flux of $10^{-5}\,\mathrm{Jy}$ at $15\,\mathrm{\mu m}$ (which roughly corresponds to the detection limits at $0.5\arcsec$) translates into a mass of $5\,M_\mathrm{Jup}$ for \mbox{\object{LHS 1140}} and $8\,M_\mathrm{Jup}$ for \mbox{\object{TOI-1468}}.

However, we find that the noise level in the background-limited region is an order of magnitude too high compared to the predictions of the \texttt{jwst} pipeline. This discrepancy is investigated in Appendix~\ref{app:detnoise}.

\subsection{New astrometric companions}

\begin{figure*}
    \centering
    \includegraphics[width=\linewidth]{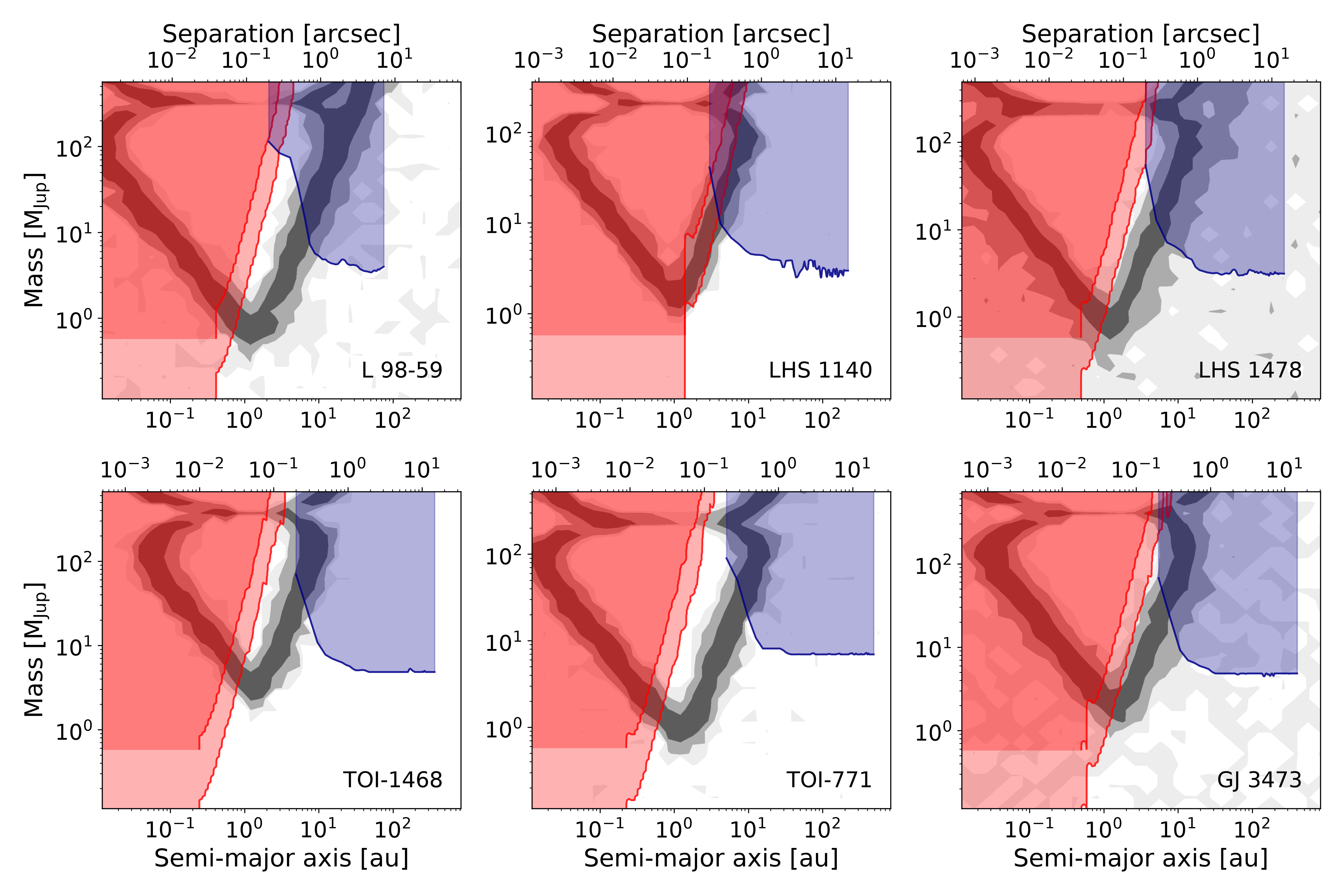}
    \caption{Illustrative detection limits and \texttt{GaiaPMEX} astrometric fits for our six targets.
    Red shaded areas indicate regions excluded (at a 98\% detection-probability threshold) by archival radial velocity data for circular orbits ($e = 0$), shown for edge-on ($i = 90^\circ$, outer light-red boundary) and nearly face-on ($i = 10^\circ$, inner dark-red boundary) inclinations. The sharp step in the RV exclusion boundary marks the transition between the LPA regime (orbital periods shorter than the RV time baseline) and the less sensitive RMS regime at longer periods. Blue shaded areas indicate the $5\sigma$ detection limits of a representative MIRI F1500W epoch (which are nearly identical across visits for a given target), assuming a fiducial age of $5\,\mathrm{Gyr}$. Gray regions show the $68.3\%$, $95.4\%$, and $99.7\%$ confidence regions on companion mass and semi-major axis derived by \texttt{GaiaPMEX}.}
    \label{fig:gpmex-combined}
\end{figure*}

For all six targets, \textit{Gaia} DR3 astrometry alone rejects the no-companion hypothesis at a significance level $\ge 2.3\sigma$ ($p \le 2.1\%$), with three targets exceeding $3\sigma$ ($p < 0.27\%$; \mbox{\object{LHS 1140}}, \mbox{\object{TOI-1468}}, and \mbox{\object{TOI-771}}; see Table~\ref{tab:targets}). \texttt{GaiaPMEX}  provides heavily degenerate constraints on the companion mass and semi-major axis, shown in Fig.~\ref{fig:gpmex-combined}. The observed RUWE excesses are unlikely to arise from stellar activity or flares \citep{flo2026}, nor from contamination by nearby sources: all six targets have \textit{Gaia} DR3 \texttt{ipd\_frac\_multi\_peak} $\le 1\%$ (below the $2\%$ threshold of \citealt{gaiapmex2025, flo2026}), no cataloged \textit{Gaia} DR3 neighbors within $2\arcsec$, and no off-axis sources down to $0.2\arcsec$ in our JWST/MIRI images.

Radial velocity measurements and direct imaging can partially lift the degeneracy between mass and semi-major axis, and substantially restrict the parameter space to substellar companions. Figure~\ref{fig:gpmex-combined} illustrates this complementarity. It has to be noted that the actual RV exclusion regions depend on inclination and eccentricity, and the direct-imaging mass limits depend on the system age. In our joint MCMC analysis, we do not rely on these illustrative 1D detection limits, but instead use the per-epoch flux upper-limit maps converted to mass according to the sampled system age and four-dimensional ($m,a,e,i$) RV non-detection probabilities.

\subsection{Constraints on companions}
\label{sec:companions}

\begin{figure*}
    \centering
    \includegraphics[width=1\linewidth]{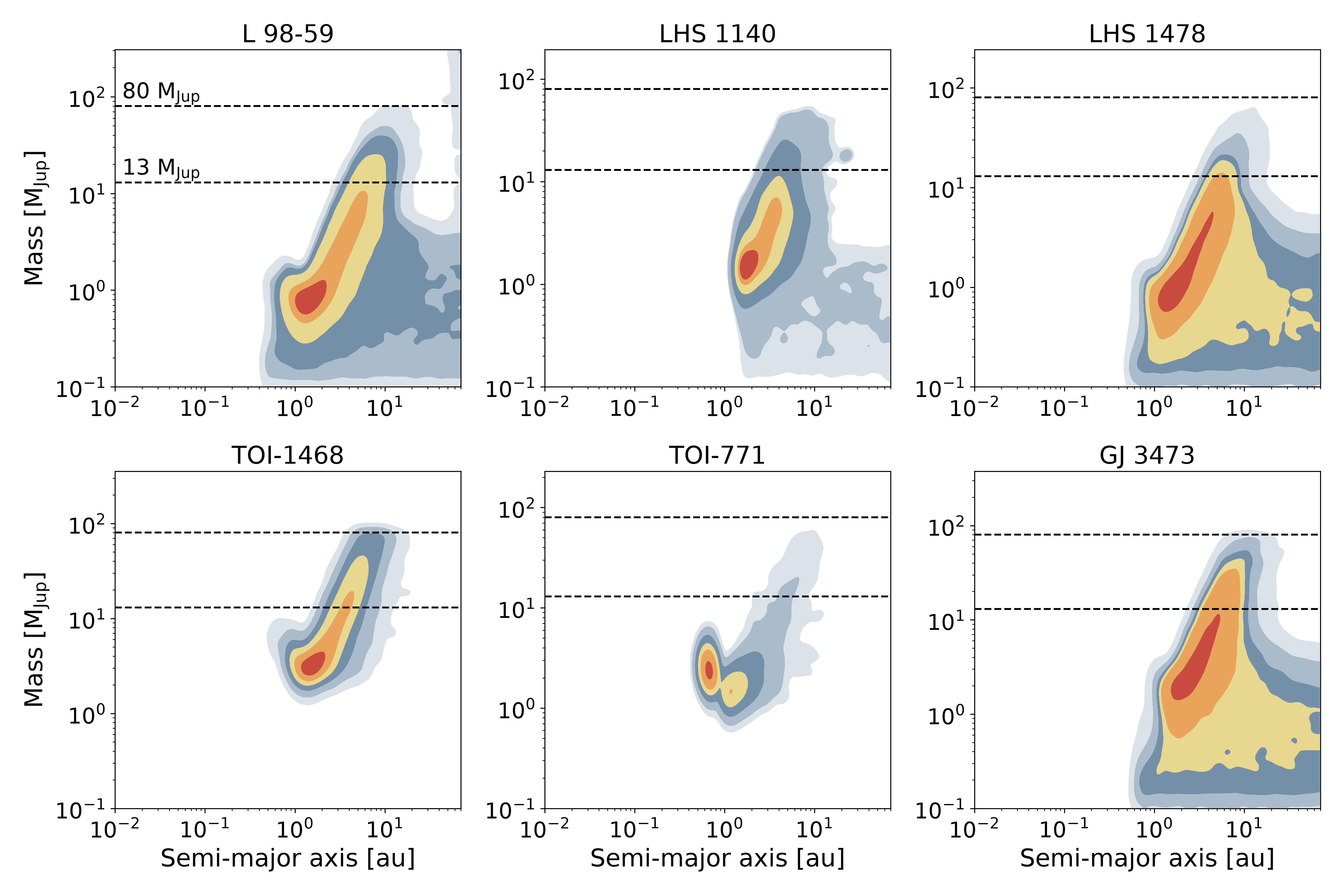}
    \caption{Posterior distributions in mass--semi-major axis space. Red, orange, yellow, dark-gray, gray and light-gray colored contours indicate respectively $0.5\sigma$, $1\sigma$, $1.5\sigma$, $2\sigma$, $2.5\sigma$ and $3 \sigma$ equivalent credible levels for a two-dimensional Gaussian distribution (corresponding to $12\%, 39\%, 68\%, 86\%, 96\%, 99\%$ enclosed probabilities). The axes' extents correspond to the bounds of the priors of the MCMC on mass and semi-major axis. Horizontal lines located at $13\,M_\mathrm{Jup}$ and $80\,M_\mathrm{Jup}$ denote the deuterium- and hydrogen-burning limits.}
    \label{fig:mass-sma-plots}
\end{figure*}

The mass--semi-major axis posterior distributions for all our targets are shown in Fig.~\ref{fig:mass-sma-plots}, and their modes, two-dimensional credible extents, and mass-regime probabilities are summarized in Table~\ref{tab:companion_constraints}. Radial velocities and direct imaging largely constrain the companion masses to substellar masses, and for each of our six targets, the probability that the companion's mass exceeds $80\,M_\mathrm{Jup}$ is below $0.5\%$. 

The extent of the contours directly reflects the significance of the \textit{Gaia} astrometric signal. For \mbox{\object{TOI-771}} ($\sigma_\textit{Gaia}=3.5$) and \mbox{\object{TOI-1468}} ($\sigma_\textit{Gaia}=4.2$), the posterior distributions are closed up to $3\sigma$, without reaching the bounds of the priors. The $1.5\sigma$ credible regions ($68\%$ for a two-dimensional Gaussian distribution) correspond respectively to $a\approx0.5\text{--}2\,\mathrm{au}$ and $m\approx1\text{--}4\,M_\mathrm{Jup}$ for \mbox{\object{TOI-771}}, with $\mathbb{P}(m<13\,M_\mathrm{Jup})=97.8\%$, largely pointing to a giant planet, and $a\approx1\text{--}7\,\mathrm{au}$ and $m\approx 2\text{--}45\,M_\mathrm{Jup}$ for \mbox{\object{TOI-1468}} ($\mathbb{P}(m<13\,M_\mathrm{Jup})=69.1\%$), compatible with a giant planet or a brown dwarf. On the other hand, for \mbox{\object{L 98-59}}, \mbox{\object{GJ 3473}}, and \mbox{\object{LHS 1478}} ($\sigma_\textit{Gaia} = 2.3\text{--}2.9$), contours at respectively $2\sigma$, $1.5\sigma$ and $1.5\sigma$ already reach the bounds of the priors ($a=70\,\mathrm{au}$), reflecting the inability to reject the single-star hypothesis at $3\sigma$ level.

\begin{table*}
\caption{Constraints on the companion semi-major axis ($a$) and mass ($m$) from the joint MCMC analysis.}
\label{tab:companion_constraints}
\centering
\setlength{\tabcolsep}{4pt}
\renewcommand{\arraystretch}{1.15}
\begin{tabular}{l c l c c c c c c c c}
\hline\hline
Target & $\sigma_{\textit{Gaia}}$ & Param. & Mode & $1\sigma$ & $1.5\sigma$ & $2\sigma$ & $2.5\sigma$ & $3\sigma$ & $\mathbb{P}(m < 13\,M_{\mathrm{Jup}})$ & $\mathbb{P}(m > 80\,M_{\mathrm{Jup}})$ \\
 & & & & (39\%) & (68\%) & (86\%) & (96\%) & (99\%) & (\%) & (\%) \\
\hline
LHS~1140 & 4.4 & $a$ [au] & 1.7 & $1.4\text{--}4.3$ & $1.3\text{--}5.7$  & $1.2\text{--}8.9$ & $> 1.1$ & $> 1.1$ & 94.6 & $< 0.01$ \\
&  & $m$ [$M_{\mathrm{Jup}}$] & 1.5 & $0.99\text{--}7.0$ & $0.80\text{--}11$  & $0.58\text{--}26$  & $0.19\text{--}49$  & $0.11\text{--}53$  &  & \\[2pt]
TOI-1468 & 4.2 & $a$ [au] & 1.5 & $1.0\text{--}4.5$  & $0.88\text{--}6.6$ & $0.79\text{--}9.9$ & $0.65\text{--}13$  & $0.49\text{--}19$ & 69.1 & 0.40 \\
         & & $m$ [$M_{\mathrm{Jup}}$] & 3.1 & $2.3\text{--}19$ & $2.0\text{--}45$ & $1.7\text{--}78$ & $1.5\text{--}91$ & $1.2\text{--}101$  &  &  \\[2pt]
TOI-771  & 3.5 & $a$ [au] & 0.67 & $0.54\text{--}1.2$ & $0.52\text{--}1.8$ & $0.47\text{--}2.7$ & $0.44\text{--}6.6$ & $0.43\text{--}12$  & 97.8 & 0.04 \\
         &  & $m$ [$M_{\mathrm{Jup}}$] & 2.4  & $1.4\text{--}3.7$ & $1.0\text{--}4.3$ & $0.84\text{--}5.3$ & $0.68\text{--}20$  & $0.59\text{--}58$  &  & \\
\hline
L~98-59  & 2.9 & $a$ [au] & 1.4  & $0.85\text{--}6.3$ & $0.69\text{--}10$  & $> 0.60$ & $> 0.47$ & $> 0.41$ & 92.7\tablefootmark{a} & 0.47 \\
         & & $m$ [$M_{\mathrm{Jup}}$] & 0.78 & $0.46\text{--}11$  & $0.29\text{--}25$  & $0.15\text{--}39$  & $> 0.12$ & \ldots &   &  \\[2pt]
GJ~3473  & 2.7 & $a$ [au] & 2.3  & $1.2\text{--}8.9$  & $> 1.1$ & $> 0.69$ & $> 0.60$ & $> 0.52$ & 89.1\tablefootmark{a} & 0.07 \\
         & & $m$ [$M_{\mathrm{Jup}}$] & 2.3 & $0.56\text{--}34$  & $0.23\text{--}44$  & $0.14\text{--}54$  & $< 74$ & $< 87$  &   &  \\[2pt]
LHS~1478 & 2.3 & $a$ [au] & 1.5  & $0.88\text{--}7.8$ & $> 0.82$ & $> 0.65$ & $> 0.52$  & $> 0.47$ & 95.6\tablefootmark{a} & 0.09 \\
         & & $m$ [$M_{\mathrm{Jup}}$] & 0.88 & $0.30\text{--}14$  & $0.17\text{--}18$  & $0.14\text{--}21$  & $< 34$ & $< 62$ & & \\
\hline
\end{tabular}
\tablefoot{Targets are ordered by decreasing Gaia astrometric significance $\sigma_{\textit{Gaia}}$ (Table~\ref{tab:targets}); the horizontal line separates the three substellar companions ($\sigma_{\textit{Gaia}} > 3$) from the three candidates ($\sigma_{\textit{Gaia}} < 3$). Modes and intervals give the maximum-density location and projected bounding extents of the 2D highest posterior density (HPD) contours in $(\log_{10} a, \log_{10} m)$ space shown in Fig.~\ref{fig:mass-sma-plots}, corresponding to two-dimensional Gaussian $\sigma$-equivalent enclosed probabilities. Because $a$ and $m$ are strongly correlated along the astrometric degeneracy ridge, the rectangular product of the reported extents overestimates the true 2D credible region. One-sided bounds ($>$ or $<$) indicate that the opposite edge of the contour reaches the MCMC prior boundary ($a \in [0.01, 70]\,\mathrm{au}$, $m \in [0.1\,M_{\mathrm{Jup}}, M_\star]$); an ellipsis (\ldots) denotes a contour spanning both prior bounds in mass. The probabilities $\mathbb{P}(m < 13\,M_{\mathrm{Jup}})$ and $\mathbb{P}(m > 80\,M_{\mathrm{Jup}})$ are computed directly from the MCMC chains.
\tablefoottext{a}{For targets whose contours reach the prior boundaries, $\mathbb{P}(m < 13\,M_{\mathrm{Jup}})$ includes probability mass in the prior-limited low-mass, wide-orbit tail and depends on the priors.}
}
\end{table*}

\begin{figure}
\centering
    \includegraphics[width=0.8\linewidth]{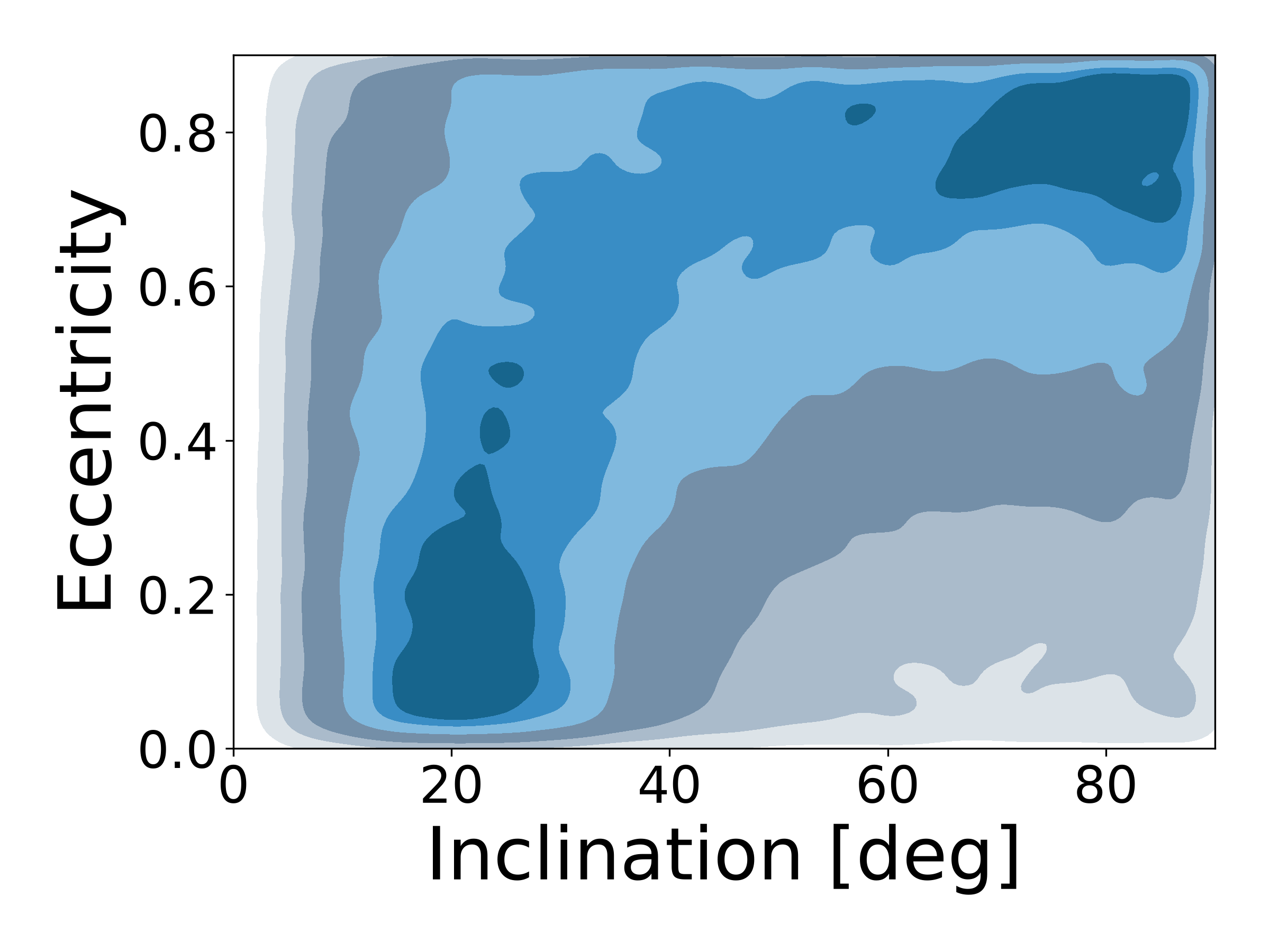}
    \caption{Inclination--eccentricity posterior distribution for \mbox{\object{LHS 1140}}. The axes' extents correspond to the bounds of the priors of the MCMC. Dark-blue, blue, light-blue, dark-gray, gray and light-gray colored contours indicate respectively $0.5\sigma$, $1\sigma$, $1.5\sigma$, $2\sigma$, $2.5\sigma$ and $3 \sigma$ equivalent credible levels for a two-dimensional Gaussian distribution.}
    \label{fig:i-e-plot}
\end{figure}

\mbox{\object{LHS 1140}} is a special case. Despite having the largest astrometric significance ($\sigma_\textit{Gaia} = 4.4$) among the sample and complete exclusion of stellar solutions, its posterior distribution is more broadly spread than those of \mbox{\object{TOI-771}} and \mbox{\object{TOI-1468}}, even though contours are still closed up to $2\sigma$ ($a\approx 1\text{--}9\,\mathrm{au}$ and $ m\approx 0.6\text{--}26\,M_\mathrm{Jup}$). This is a consequence of a tension between astrometric signal and radial velocity constraints that does not exist for the other targets. As shown in Fig.~\ref{fig:i-e-plot}, orbits close to the transit plane with medium to low eccentricities are disfavored, while high-eccentricity or nearly face-on orbits are preferred. We note however that edge-on circular orbits with specific orbital parameters, while unlikely, are compatible with both astrometry and radial velocities.

% ------------------ %
% !-- Discussion --! %
% ------------------ %

\section{Discussion}
\label{sec:discussion}

\subsection{Impact for future JWST/MIRI observations}
\label{sec:impact}

Provided that speckle noise does not dominate the residual image, the statistical framework developed in this paper remains perfectly applicable to other observations. For instance, when the observations of science and reference targets are taken consecutively, as for \citet{twa7}, the stability of the optics of the JWST over time allows for residual data effectively free of speckles. Additionally, thanks to the speckle removal step through symmetry, detection limits in F2100W data \citep{rubin2025, rubin2026} can also be improved at small separations. Knowledge of the true sensitivity of the JWST in coronagraphic and non-coronagraphic imaging is also essential for the planning of future JWST surveys, which might be of great importance when directly imaging companions detected by \textit{Gaia} DR4.

The main difficulty with our statistical framework comes from the knowledge of the statistical distribution of the underlying pixels, and empirical validation of the $S/N$ distribution, shown in Fig.~\ref{fig:snr-inj-n-dist}, is essential. While photon noise is independent across pixels and well approximated by a Gaussian distribution, other sources of noise, such as differences in pixel response, are not guaranteed to be Gaussian. However, at $15\,\mu\mathrm{m}$, ignoring pixel correlations, the effective number of pixels that a unit-sum PSF $p$ spans is $N_{\mathrm{eff}}=\left( \sum_i p_i^2\right)^{-1} = 78$. Figure~\ref{fig:snr-inj-n-dist} is thus likely a consequence of the Central Limit Theorem. The use of a dither pattern, in addition to enabling an efficient subtraction of the background and detector artifacts, increases $N_\mathrm{eff}$ by the number of dithers used, guaranteeing even further the validity of the Central Limit Theorem.

Finally, the assumption of a radially symmetric noise profile is not strictly necessary. For MIRI coronagraphic observations, the use of radial bins might not be suitable because of the transitions of the Four-Quadrant Phase Masks. In fact, any partition of the image remains valid, provided that the noise level is roughly constant inside each bin.

\subsection{Formation mechanism of the companions }
\label{sec:astro_disc}

The new companions found in this paper have masses in the range $1\text{--}45\,M_\mathrm{Jup}$ and semi-major axes in the $0.5\text{--}10\,\mathrm{au}$ range. They add to the numerous companions with similar mass and  semi-major axis found by \citet{flo2026} around nearby ($\leq 15\,\mathrm{pc}$) low-mass M dwarfs, using \textit{Gaia}. These companions were not found by RV surveys due to limited time coverage. As models have difficulties forming such massive companions via core accretion, \citet{flo2026} pointed toward alternative mechanisms such as disk gravitational instability \citep[e.g.,][]{boss2023}, while top-down, binary-like fragmentation remains another plausible channel at the higher-mass end.

Large-scale demographic studies indicate the existence of a brown dwarf desert, separating bottom-up core accretion from top-down fragmentation, at a seemingly universal companion-to-star mass ratio of $q \sim 0.02$ \citep{thompson2026, cui2026}. For our targets, this boundary corresponds to companion masses between $3.9$ and $7.5\,M_\mathrm{Jup}$. In our joint fits (Fig.~\ref{fig:mass-sma-plots} and Table~\ref{tab:companion_constraints}), all six posterior modes lie below this threshold, and for \mbox{\object{TOI-771}}, the entire $1.5\sigma$ ($68\%$) credible interval ($1.0\text{--}4.3\,M_\mathrm{Jup}$) remains below $q = 0.02$. While such masses would formally be compatible with pebble accretion, this process is limited around M dwarfs by a low solid matter budget, pebble isolation, and fast inward migration \citep{liu2019, burn2021, schlecker2022, pan2024}.

Figure~\ref{fig:i-e-plot} shows that the tension between astrometric signal and flat radial velocities for \mbox{\object{LHS 1140}} can be resolved with nearly face-on orbits, which would favor the binary-like formation scenario. The constraints on the inclination of the orbits will be significantly improved with the forthcoming \textit{Gaia} DR4 data release.

\subsection{Impact of the outer companions on the inner systems}

Five of our six targets (\mbox{\object{LHS 1140}}, \mbox{\object{L 98-59}}, \mbox{\object{TOI-1468}}, \mbox{\object{GJ 3473}}, \mbox{\object{TOI-771}}) host compact systems of low-mass inner planets, with orbital periods ranging from approximately 1 to 25 days. \mbox{\object{LHS 1140}} hosts two transiting planets (plus a potential non-transiting RV planet), including \mbox{\object{LHS 1140 b}}, a potentially water-rich planet in the conservative habitable zone (HZ), also located on the atmosphere-retaining side of the cosmic shoreline. Noticeably, according to \citet{pass2025}, \mbox{\object{LHS 1140 b}} is one of the most likely known planets among all identified similar systems potentially capable of retaining an atmosphere against the strong XUV stellar flux. The planet's equilibrium temperature is low enough to allow for the presence of liquid water if it does retain an atmosphere. Based on JWST data, this planet has lost its hydrogen/helium envelope but may still possess an atmosphere \citep{Cadieux2024b}; the latter also consider this planet as  the leading candidate for an ocean planet. This is therefore a very promising system, on which a significant amount of JWST observing time is allocated. \mbox{\object{L 98-59}} has a particularly rich architecture, with five known planets, three transiting and two detected through radial velocities; the outermost planet, \mbox{\object{L 98-59 f}} (23.1 days), is located in the conservative HZ \citep{demangeon2021, cadieux2025}. \mbox{\object{TOI-1468}} hosts a rocky super-Earth and a larger, likely volatile-rich mini-Neptune, both interior to the HZ \citep{chaturvedi2022}. \mbox{\object{GJ 3473}} hosts a transiting rocky super-Earth and a non-transiting RV planet near the inner HZ boundary \citep{kemmer2020}, while \mbox{\object{TOI-771}} hosts a transiting super-Earth and a non-transiting RV planet, both interior to the HZ \citep{lacedelli2025}. 

The outer companions identified in this work raise the question of the long-term dynamical stability of the inner planetary systems. Given the current uncertainties in the orbital parameters of the outer companions, a comprehensive dynamical analysis is beyond the scope of the present paper. However, to illustrate the potential of such studies, we performed preliminary dynamical investigations of the emblematic \mbox{\object{LHS 1140}} system.

First, to assess the stability of the known inner planets in the presence of an outer companion, we integrated their orbits using the hybrid integrator within the Mercury $N$-body integration package \citep{chambers1999}, which follows the Wisdom-Holman mapping when planets' orbits are well separated \citep{wisdom1991}. The inner system was found to be stable regardless of the mutual inclination of the outer companion compatible with the \textit{Gaia} solutions. In the case of an edge-on orbit (no mutual inclination), the companion's eccentricities were limited to $0.5$ for a $1\,\mathrm{au}$, $1\,M_\mathrm{Jup}$ companion and $0.8$ for a $5\,\mathrm{au}$, $10\,M_\mathrm{Jup}$ companion. More detailed simulations will be performed once the orbital properties of the outer companions are known.

Second, we constrained the efficiency with which planetesimals scattered by the outer companion in the \mbox{\object{LHS 1140}} system may reach the inner planetary region and potentially deliver water to the inner planets. Such scattering is a natural byproduct of giant planet formation and migration \citep{walsh2011, raymond2017}, and one likely source of some of Earth's water. Simulations started with a population of $1000$ massless planetesimals that were spread in belts with radii between $1$ and $3.5$ times the Hill radius from the outer companion (with $500$ particles each interior and exterior to its orbit). For simplicity, we assumed that the outer companion follows a circular orbit coplanar with the inner planets. This is a strong simplifying assumption, as our joint MCMC analysis indicates that low-eccentricity, edge-on configurations are disfavored for \mbox{\object{LHS 1140}} (Sect.~\ref{sec:companions}, Fig.~\ref{fig:i-e-plot}), although they remain marginally compatible with the data. The central star was inflated to the orbital radius of the outermost of the known inner planets. This was done to easily (and with low computational cost, given that the timestep is linked with the innermost resolved orbit of the system) keep track of the planetesimals that crossed into the inner planet region. These are the objects that could potentially deliver water to the planets, either via direct collision \citep{walsh2011, raymond2017} or by disrupting or sublimating, leaving behind water-rich gas that could potentially be accreted \citep{kral2024}. Any planetesimal that passed farther than $1000\,\mathrm{au}$ from the star was considered to be ejected into interstellar space. This corresponds to the ionization radius within a relatively dense stellar cluster \citep{tremaine1993}. Each simulation ran for $10\,\mathrm{Myr}$. We calibrated our results to the Solar System by performing an identical simulation using Jupiter as the sole outer companion (assuming a circular orbit), with Mars' orbit as the Sun's radius. We evaluated the efficiency of water delivery via planetesimal scattering in the \mbox{\object{LHS 1140}} system by comparison with the Solar System. The key outcome that we determined in our simulations was the ratio of the number of scattered planetesimals that crossed inner planets' orbits (and hence collided with the inflated star) to the total number of planetesimals that were lost, either by ejection, collision with a planet, or collision with the star. We calibrated relative to the number of planetesimals lost rather than the total number of planetesimals in the disk because our simulations finished with some surviving planetesimals. For the Solar System case, the ratio was $0.57$. In \mbox{\object{LHS 1140}}, for an outer companion with $(m, a)=(1\,M_\mathrm{Jup}, 1\,\mathrm{au})$, this ratio was $0.65$. For $(m, a) = (3 \,M_\mathrm{Jup}, 3\,\mathrm{au})$, the ratio was $0.42$, and for $(m, a) = (10 \,M_\mathrm{Jup}, 5\,\mathrm{au})$, it was also $0.42$. This means that the efficiency of water delivery from an outer companion is potentially comparable to that for the Solar System, with the ratio depending on the exact parameters for the outer companion. Of course, this experiment is limited, as it does not account for any of the planets' growth and orbital migration, or for the effects from the gas disk, such as gas drag acting on scattered planetesimals \citep{adachi1976, raymond2017}. While gas giant accretion must take place during the gas disk phase, the mass distribution of planetesimal populations is typically top-heavy \citep[e.g.,][]{johansen2015}: the most massive objects only interact weakly with the gaseous disk and are the most likely to cross the inner planets' orbits \citep{izidoro2015}. Our assumption that the gas disk could be neglected means that our results likely represent an upper limit on the efficiency of water delivery. Nonetheless, our simple experiment captures one plausible scenario for the origin of Earth's water \citep{raymond2017, meech2020}.

% ------------------ %
% !-- Conclusion --! %
% ------------------ %

\section{Conclusion}
\label{sec:conclusion}

In this work, we have combined $15\,\mu\mathrm{m}$ JWST/MIRI observations from the Hot Rocks and Rocky Worlds programs with archival radial velocity data and \textit{Gaia} DR3 astrometry in a joint MCMC framework to constrain the presence of outer companions around six nearby M dwarfs hosting inner rocky planets and sub-Neptunes. Our main results are summarized below:
\begin{itemize}
    \item By estimating the variance of the noise directly with the unconvolved residual pixels and propagating it analytically through the convolution, our method avoids overestimating the small-sample statistics penalty intrinsic to convolved maps \citep{mawet2014}. This framework allows us to search for companions much closer to the host star and improves the effective sensitivity of JWST/MIRI at small angular separations, and is by design directly applicable to other MIRI high-contrast coronagraphic and non-coronagraphic imaging observations, provided that the residual speckle noise is adequately mitigated.
    \item We detect no new point-source candidates around any of our targets in the JWST images, even when combining multiple exposures. Our statistical framework probes sub-$\lambda/D$ separations down to an inner working angle of $0.2\arcsec$ (projected separations of $2.1\text{--}5.5\,\mathrm{au}$ across our sample), achieving $5\sigma$ contrasts of $(1\text{--}3)\times 10^{-2}$ at $0.2\arcsec$ and $\sim 10^{-3}$ at $0.5\arcsec$. Accessing the $<0.5\arcsec$ regime is essential, as this is where direct imaging constrains the \textit{Gaia} astrometric solutions for most of our targets. Using the evolutionary models of \citet{wilkinson2026}, our flux-to-mass conversion further extends down to $0.3\,M_\mathrm{Jup}$ at $1\,\mathrm{Gyr}$ (the lowest age considered in our priors).
    \item \textit{Gaia} astrometry alone rejects the no-companion hypothesis at a significance $\ge 2.3\sigma$ ($p \le 2.1\%$) for our six targets, among which three exceed $3\sigma$, while leaving strong degeneracies between mass and semi-major axis. Joint MCMC orbital fits, combining non-detections in radial velocity and direct-imaging upper flux limits, partially lift these degeneracies and largely exclude stellar companions, restricting the allowed companion parameter space typically to $1\text{--}45\,M_\mathrm{Jup}$ and $0.5\text{--}10\,\mathrm{au}$. These results mark a step towards the identification and study of  Solar System analogues.
\end{itemize}

Further analysis of these systems will be enabled with forthcoming data. JWST/MIRI F1140C coronagraphic observations of \mbox{\object{LHS 1140}} and \mbox{\object{L 98-59}}, scheduled in Cycle 5 (GO Program ID 11481; PI: A.-M. Lagrange), will improve the current detection limits, thanks to an observational setup optimized for high-contrast imaging. If the quality of the residuals is comparable to \citet{twa7}, the statistical framework developed here will be fully applicable. Crucially, \textit{Gaia} DR4 is expected to lift the mass--semi-major axis degeneracy for companions with orbital periods below or comparable to the DR4 baseline of $5.5$ years and provide improved constraints on the other orbital properties of the companions found in this paper, in particular their eccentricities and the inclination of their orbits.

Once fully characterized, the companions will offer the opportunity for detailed dynamical simulations of systems with inner low-mass planets and outer giant companions, as well as the study of volatile delivery into the inner systems.

\section*{Data availability}

All JWST/MIRI data used in this paper are publicly available on the Mikulski Archive for Space Telescopes (MAST) at \url{https://doi.org/10.17909/dsf2-8317} and were calibrated using the \texttt{jwst} calibration pipeline (\url{https://github.com/spacetelescope/jwst}). Archival astrometric, radial-velocity, and catalog data were retrieved programmatically from the ESA \textit{Gaia} Archive (\url{https://gea.esac.esa.int/archive/}, including the queries performed by \texttt{GaiaPMEX}), the NASA Exoplanet Archive (\url{https://exoplanetarchive.ipac.caltech.edu/}), the Data \& Analysis Center for Exoplanets (DACE; \url{https://dace.unige.ch/}), the CARMENES data archive (\url{https://carmenes.cab.inta-csic.es/}), and the SIMBAD (\url{https://simbad.cds.unistra.fr/simbad/}) and VizieR (\url{https://vizier.cds.unistra.fr/}) databases.

The evolutionary and atmospheric model generation is implemented in \texttt{exoweave} (\url{https://github.com/ChristianSWilkinson/exoweave}) and, for ATMO and BHAC models, precomputed grids are available at \url{https://perso.ens-lyon.fr/isabelle.baraffe/}. The \texttt{oplanet} Python package (\url{https://github.com/jonas-wm/oplanet}) implements the routines used to interpolate these evolutionary grids and to query the NASA Exoplanet Archive, VizieR, SIMBAD, and \textit{Gaia} DR3 for sources within a given field of view. The JWST/MIRI direct-imaging reduction and upper-limit methods are implemented and publicly available in \texttt{mirix\_rdi} (\url{https://github.com/jonas-wm/mirix_rdi}). All data and code required to reproduce the results presented in this work are publicly available. The derived flux upper-limit maps are also available from the corresponding author upon request.

\begin{acknowledgements}
    This project received funding from the European Research Council (ERC) under the European Union's Horizon 2020 research and innovation programme (COBREX; grant agreement No.~885593). This work is based in part on observations made with the NASA/ESA/CSA James Webb Space Telescope. The data were obtained from the Mikulski Archive for Space Telescopes at the Space Telescope Science Institute, which is operated by the Association of Universities for Research in Astronomy, Inc., under NASA contract NAS5-03127 for JWST. These observations are associated with programs 3077, 3730, 9235, 12498 and 12656. This work presents results from the European Space Agency (ESA) space mission Gaia. Gaia data are being processed by the Gaia Data Processing and Analysis Consortium (DPAC). Funding for the DPAC is provided by national institutions, in particular the institutions participating in the Gaia MultiLateral Agreement (MLA). The Gaia mission website is \url{https://www.cosmos.esa.int/gaia}. The Gaia archive website is \url{https://archives.esac.esa.int/gaia}. This research has made use of the NASA Exoplanet Archive, which is operated by the California Institute of Technology, under contract with the National Aeronautics and Space Administration under the Exoplanet Exploration Program. This publication makes use of The Data \& Analysis Center for Exoplanets (DACE), which is a facility based at the University of Geneva (CH) dedicated to extrasolar planets data visualisation, exchange and analysis. DACE is a platform of the Swiss National Centre of Competence in Research (NCCR) PlanetS, federating the Swiss expertise in Exoplanet research. The DACE platform is available at \url{https://dace.unige.ch}. This work is based on data from the CARMENES data archive at CAB (INTA-CSIC). The CARMENES archive is part of the
    Spanish Virtual Observatory project (\url{http://svo.cab.inta-csic.es}),
    funded by MCIN/AEI/10.13039/501100011033 through grant PID2023-146210NB-I00. During the preparation of this manuscript, the lead author used Google Gemini 4 Argon for language editing and rephrasing of author-written text, as well as GitHub Copilot strictly for code auto-completion. No text or code has been generated autonomously by a large language model, and the lead author takes full responsibility for the content of this publication.
     %This work made use of \texttt{Astropy} \citep{astropy2022}, \texttt{NumPy} \citep{harris2020}, \texttt{SciPy} \citep{virtanen2020}, and \texttt{Matplotlib} \citep{hunter2007}.
\end{acknowledgements}

% -------------------- %
% !-- Bibliography --! %
% -------------------- %

\bibliographystyle{aa}
\bibliography{bibliography}

\begin{thebibliography}{80}
\expandafter\ifx\csname natexlab\endcsname\relax\def\natexlab#1{#1}\fi

\bibitem[{{Adachi} {et~al.}(1976){Adachi}, {Hayashi}, \& {Nakazawa}}]{adachi1976}
{Adachi}, I., {Hayashi}, C., \& {Nakazawa}, K. 1976, Progress of Theoretical Physics, 56, 1756

\bibitem[{{Anglada-Escud{\'e}} {et~al.}(2016){Anglada-Escud{\'e}}, {Amado}, {Barnes}, {Berdi{\~n}as}, {Butler}, {Coleman}, {de La Cueva}, {Dreizler}, {Endl}, {Giesers}, \& et~al.}]{proxima2016}
{Anglada-Escud{\'e}}, G., {Amado}, P.~J., {Barnes}, J., {et~al.} 2016, \nat, 536, 437

\bibitem[{{Baraffe} {et~al.}(2015){Baraffe}, {Homeier}, {Allard}, \& {Chabrier}}]{bhac}
{Baraffe}, I., {Homeier}, D., {Allard}, F., \& {Chabrier}, G. 2015, \aap, 577, A42

\bibitem[{{Beard} {et~al.}(2022){Beard}, {Robertson}, {Kanodia}, {Lubin}, {Ca{\~n}as}, {Gupta}, {Holcomb}, {Jones}, {Libby-Roberts}, {Lin}, \& et~al.}]{beard2022}
{Beard}, C., {Robertson}, P., {Kanodia}, S., {et~al.} 2022, \apj, 936, 55

\bibitem[{{Blain} {et~al.}(2021){Blain}, {Charnay}, \& {B{\'e}zard}}]{blain2021}
{Blain}, D., {Charnay}, B., \& {B{\'e}zard}, B. 2021, \aap, 646, A15

\bibitem[{{Boccaletti} {et~al.}(2022){Boccaletti}, {Cossou}, {Baudoz}, {Lagage}, {Dicken}, {Glasse}, {Hines}, {Aguilar}, {Detre}, {Nickson}, \& et~al.}]{boccaletti2022}
{Boccaletti}, A., {Cossou}, C., {Baudoz}, P., {et~al.} 2022, \aap, 667, A165

\bibitem[{{Bonfanti} {et~al.}(2024){Bonfanti}, {Brady}, {Wilson}, {Venturini}, {Egger}, {Brandeker}, {Sousa}, {Lendl}, {Simon}, {Queloz}, \& et~al.}]{bonfanti2024}
{Bonfanti}, A., {Brady}, M., {Wilson}, T.~G., {et~al.} 2024, \aap, 682, A66

\bibitem[{{Boss} \& {Kanodia}(2023)}]{boss2023}
{Boss}, A.~P. \& {Kanodia}, S. 2023, \apj, 956, 4

\bibitem[{{Bowens-Rubin} {et~al.}(2026){Bowens-Rubin}, {Limbach}, {Venner}, {Franson}, {Pass}, {Vanderburg}, {Stevenson}, {Pearce}, {Tobin}, {Matthews}, \& et~al.}]{rubin2026}
{Bowens-Rubin}, R., {Limbach}, M.~A., {Venner}, A., {et~al.} 2026, \apjl, 1009, L21

\bibitem[{{Bowens-Rubin} {et~al.}(2025){Bowens-Rubin}, {Mang}, {Limbach}, {Carter}, {Stevenson}, {Wagner}, {Strampelli}, {Morley}, {Kennedy}, {Matthews}, {Vanderburg}, \& {Salama}}]{rubin2025}
{Bowens-Rubin}, R., {Mang}, J., {Limbach}, M.~A., {et~al.} 2025, \apjl, 986, L26

\bibitem[{{Bowler} {et~al.}(2015){Bowler}, {Liu}, {Shkolnik}, \& {Tamura}}]{bowler2015}
{Bowler}, B.~P., {Liu}, M.~C., {Shkolnik}, E.~L., \& {Tamura}, M. 2015, \apjs, 216, 7

\bibitem[{{Burn} {et~al.}(2021){Burn}, {Schlecker}, {Mordasini}, {Emsenhuber}, {Alibert}, {Henning}, {Klahr}, \& {Benz}}]{burn2021}
{Burn}, R., {Schlecker}, M., {Mordasini}, C., {et~al.} 2021, \aap, 656, A72

\bibitem[{Bushouse {et~al.}(2026)Bushouse, Eisenhamer, Dencheva, Davies, Greenfield, Morrison, Hodge, Simon, Grumm, Droettboom, Slavich, Sosey, Pauly, Miller, Jedrzejewski, Hack, Davis, Crawford, Law, Gordon, Regan, Cara, MacDonald, Bradley, Shanahan, Jamieson, Teodoro, Williams, Pena-Guerrero, Graham, Molter, Brandt, Hayes, Cooper, \& Clarke}]{jwst_pipeline}
Bushouse, H., Eisenhamer, J., Dencheva, N., {et~al.} 2026, {JWST Calibration Pipeline}

\bibitem[{{Cadieux} {et~al.}(2024{\natexlab{a}}){Cadieux}, {Doyon}, {MacDonald}, {Turbet}, {Artigau}, {Lim}, {Radica}, {Fauchez}, {Salhi}, {Dang}, \& et~al.}]{Cadieux2024b}
{Cadieux}, C., {Doyon}, R., {MacDonald}, R.~J., {et~al.} 2024{\natexlab{a}}, \apjl, 970, L2

\bibitem[{{Cadieux} {et~al.}(2025){Cadieux}, {L'Heureux}, {Piaulet-Ghorayeb}, {Doyon}, {Artigau}, {Cook}, {Coulombe}, {Roy}, {Lafreni{\`e}re}, {Lamontagne}, \& et~al.}]{cadieux2025}
{Cadieux}, C., {L'Heureux}, A., {Piaulet-Ghorayeb}, C., {et~al.} 2025, \aj, 170, 154

\bibitem[{{Cadieux} {et~al.}(2024{\natexlab{b}}){Cadieux}, {Plotnykov}, {Doyon}, {Valencia}, {Jahandar}, {Dang}, {Turbet}, {Fauchez}, {Cloutier}, {Cherubim}, \& et~al.}]{cadieux2024a}
{Cadieux}, C., {Plotnykov}, M., {Doyon}, R., {et~al.} 2024{\natexlab{b}}, \apjl, 960, L3

\bibitem[{{Chabrier} {et~al.}(2000){Chabrier}, {Baraffe}, {Allard}, \& {Hauschildt}}]{deuterium}
{Chabrier}, G., {Baraffe}, I., {Allard}, F., \& {Hauschildt}, P. 2000, \apjl, 542, L119

\bibitem[{{Chambers}(1999)}]{chambers1999}
{Chambers}, J.~E. 1999, \mnras, 304, 793

\bibitem[{{Charnay} {et~al.}(2018){Charnay}, {B{\'e}zard}, {Baudino}, {Bonnefoy}, {Boccaletti}, \& {Galicher}}]{charnay2018}
{Charnay}, B., {B{\'e}zard}, B., {Baudino}, J.-L., {et~al.} 2018, \apj, 854, 172

\bibitem[{{Chaturvedi} {et~al.}(2022){Chaturvedi}, {Bluhm}, {Nagel}, {Hatzes}, {Morello}, {Brady}, {Korth}, {Molaverdikhani}, {Kossakowski}, {Caballero}, \& et~al.}]{chaturvedi2022}
{Chaturvedi}, P., {Bluhm}, P., {Nagel}, E., {et~al.} 2022, \aap, 666, A155

\bibitem[{{Chauvin} {et~al.}(2004){Chauvin}, {Lagrange}, {Dumas}, {Zuckerman}, {Mouillet}, {Song}, {Beuzit}, \& {Lowrance}}]{chauvin2004}
{Chauvin}, G., {Lagrange}, A.-M., {Dumas}, C., {et~al.} 2004, \aap, 425, L29

\bibitem[{{Cui} {et~al.}(2026){Cui}, {Xiao}, {Feng}, {Liu}, {Nayakshin}, {Hall}, {Guo}, {Lai}, {Ogihara}, {Rui}, \& et~al.}]{cui2026}
{Cui}, K., {Xiao}, G.-Y., {Feng}, F., {et~al.} 2026, Proceedings of the National Academy of Science, 123, e2524764123

\bibitem[{{Delorme} {et~al.}(2013){Delorme}, {Gagn{\'e}}, {Girard}, {Lagrange}, {Chauvin}, {Naud}, {Lafreni{\`e}re}, {Doyon}, {Riedel}, {Bonnefoy}, \& et~al.}]{delorme2013}
{Delorme}, P., {Gagn{\'e}}, J., {Girard}, J.~H., {et~al.} 2013, \aap, 553, L5

\bibitem[{{Demangeon} {et~al.}(2021){Demangeon}, {Zapatero Osorio}, {Alibert}, {Barros}, {Adibekyan}, {Tabernero}, {Antoniadis-Karnavas}, {Camacho}, {Su{\'a}rez Mascare{\~n}o}, {Oshagh}, \& et~al.}]{demangeon2021}
{Demangeon}, O.~D.~S., {Zapatero Osorio}, M.~R., {Alibert}, Y., {et~al.} 2021, \aap, 653, A41

\bibitem[{{Destriez} {et~al.}(2026){Destriez}, {Lagrange}, {H{\'e}brard}, {Kiefer}, {Rubini}, {Lefevre-Forjan}, {Arenou}, {Lam}, {Bogat}, {Girard}, {Jensen-Clem}, {Salama}, \& {Skaf}}]{flo2026}
{Destriez}, F., {Lagrange}, A.-M., {H{\'e}brard}, G., {et~al.} 2026, arXiv e-prints, arXiv:2610.31006

\bibitem[{{Diamond-Lowe} {et~al.}(2023){Diamond-Lowe}, {Mendonca}, {Akin}, {Allen}, {Baungaard}, {Borsato}, {Buchhave}, {Burgasser}, {Demory}, {Espinoza}, \& et~al.}]{hotrocks}
{Diamond-Lowe}, H., {Mendonca}, J.~M., {Akin}, C.~J., {et~al.} 2023, {The Hot Rocks Survey: Testing 9 Irradiated Terrestrial Exoplanets for Atmospheres}, JWST Proposal. Cycle 2, ID. \#3730

\bibitem[{{Dicken} {et~al.}(2024){Dicken}, {Mar{\'\i}n}, {Shivaei}, {Guillard}, {Libralato}, {Glasse}, {Gordon}, {Cossou}, {Kavanagh}, {Temim}, {Flagey}, {Klaassen}, {Rieke}, {Wright}, {Alberts}, {Azzollini}, {{\'A}lvarez-M{\'a}rquez}, {Bouchet}, {Bright}, {Cracraft}, {Coulais}, {Detre}, {Engesser}, {Fox}, {Gaspar}, {Gastaud}, {Glauser}, {Hines}, {Kendrew}, {Labiano}, {Lagage}, {Lee}, {Law}, {Morrison}, {Noriega-Crespo}, {Jones}, {Patapis}, {Scheithauer}, {Sloan}, \& {Tamas}}]{dicken2024}
{Dicken}, D., {Mar{\'\i}n}, M.~G., {Shivaei}, I., {et~al.} 2024, \aap, 689, A5

\bibitem[{{Dressing} \& {Charbonneau}(2015)}]{dressing2015}
{Dressing}, C.~D. \& {Charbonneau}, D. 2015, \apj, 807, 45

\bibitem[{{Edwards} {et~al.}(2021){Edwards}, {Changeat}, {Mori}, {Anisman}, {Morvan}, {Yip}, {Tsiaras}, {Al-Refaie}, {Waldmann}, \& {Tinetti}}]{edwards2021}
{Edwards}, B., {Changeat}, Q., {Mori}, M., {et~al.} 2021, \aj, 161, 44

\bibitem[{{Gillon} {et~al.}(2026){Gillon}, {Ducrot}, {Bell}, {Huang}, {Lincowski}, {Lyu}, {Maurel}, {Revol}, {Agol}, {Bolmont}, {Dong}, {Fauchez}, {Koll}, {Leconte}, {Meadows}, {Selsis}, {Turbet}, {Charnay}, {Delrez}, {Demory}, {Householder}, {Zieba}, {Berardo}, {Dyrek}, {Edwards}, {de Wit}, {Greene}, {Hu}, {Iro}, {Kreidberg}, {Lagage}, {Lustig-Yaeger}, \& {Iyer}}]{trappist2026}
{Gillon}, M., {Ducrot}, E., {Bell}, T.~J., {et~al.} 2026, Nature Astronomy, 10, 674

\bibitem[{{Gillon} {et~al.}(2017){Gillon}, {Triaud}, {Demory}, {Jehin}, {Agol}, {Deck}, {Lederer}, {de Wit}, {Burdanov}, {Ingalls}, \& et~al.}]{trappist2017}
{Gillon}, M., {Triaud}, A. H.~M.~J., {Demory}, B.-O., {et~al.} 2017, \nat, 542, 456

\bibitem[{{Izidoro} {et~al.}(2015){Izidoro}, {Raymond}, {Morbidelli}, {Hersant}, \& {Pierens}}]{izidoro2015}
{Izidoro}, A., {Raymond}, S.~N., {Morbidelli}, A., {Hersant}, F., \& {Pierens}, A. 2015, \apjl, 800, L22

\bibitem[{{Johansen} {et~al.}(2015){Johansen}, {Mac Low}, {Lacerda}, \& {Bizzarro}}]{johansen2015}
{Johansen}, A., {Mac Low}, M.-M., {Lacerda}, P., \& {Bizzarro}, M. 2015, Science Advances, 1, 1500109

\bibitem[{{Kemmer} {et~al.}(2020){Kemmer}, {Stock}, {Kossakowski}, {Kaminski}, {Molaverdikhani}, {Schlecker}, {Caballero}, {Amado}, {Astudillo-Defru}, {Bonfils}, \& et~al.}]{kemmer2020}
{Kemmer}, J., {Stock}, S., {Kossakowski}, D., {et~al.} 2020, \aap, 642, A236

\bibitem[{{Kiefer} {et~al.}(2025){Kiefer}, {Lagrange}, {Rubini}, \& {Philipot}}]{gaiapmex2025}
{Kiefer}, F., {Lagrange}, A.-M., {Rubini}, P., \& {Philipot}, F. 2025, \aap, 702, A76

\bibitem[{{Kral} {et~al.}(2024){Kral}, {Huet}, {Bergez-Casalou}, {Th{\'e}bault}, {Charnoz}, \& {Fornasier}}]{kral2024}
{Kral}, Q., {Huet}, P., {Bergez-Casalou}, C., {et~al.} 2024, \aap, 692, A70

\bibitem[{{Lacedelli} {et~al.}(2025){Lacedelli}, {Pall{\'e}}, {Davis}, {Luque}, {Morello}, {Tabernero}, {Zapatero Osorio}, {Pozuelos}, {Jankowski}, {Nowak}, \& et~al.}]{lacedelli2025}
{Lacedelli}, G., {Pall{\'e}}, E., {Davis}, Y.~T., {et~al.} 2025, \aap, 698, A223

\bibitem[{{Lagrange} {et~al.}(2025{\natexlab{a}}){Lagrange}, {Kiefer}, {Rubini}, {Squicciarini}, {Chomez}, {Milli}, {Zurlo}, {Bouvier}, {Delorme}, {Beust}, {Mazoyer}, {Flasseur}, {Meunier}, {Mignon}, {Chauvin}, \& {Palma-Bifani}}]{emceefit}
{Lagrange}, A.-M., {Kiefer}, F., {Rubini}, P., {et~al.} 2025{\natexlab{a}}, arXiv e-prints, arXiv:2501.10488

\bibitem[{{Lagrange} {et~al.}(2025{\natexlab{b}}){Lagrange}, {Wilkinson}, {M{\^a}lin}, {Boccaletti}, {Perrot}, {Matr{\`a}}, {Combes}, {Beust}, {Rouan}, {Chomez}, \& et~al.}]{twa7}
{Lagrange}, A.-M., {Wilkinson}, C., {M{\^a}lin}, M., {et~al.} 2025{\natexlab{b}}, \nat, 642, 905

\bibitem[{{Lannier} {et~al.}(2017){Lannier}, {Lagrange}, {Bonavita}, {Borgniet}, {Delorme}, {Meunier}, {Desidera}, {Messina}, {Chauvin}, \& {Keppler}}]{pymess}
{Lannier}, J., {Lagrange}, A.~M., {Bonavita}, M., {et~al.} 2017, \aap, 603, A54

\bibitem[{{Levison} \& {Agnor}(2003)}]{levison2003}
{Levison}, H.~F. \& {Agnor}, C. 2003, \aj, 125, 2692

\bibitem[{{Li} {et~al.}(2026){Li}, {Zhou}, {Bowens-Rubin}, {Limbach}, {Diamond-Lowe}, {Walker}, {Stevenson}, {Vanderburg}, {Strampelli}, \& {Herczeg}}]{li2026}
{Li}, Y., {Zhou}, Y., {Bowens-Rubin}, R., {et~al.} 2026, \aj, 172, 26

\bibitem[{{Liu} {et~al.}(2019){Liu}, {Lambrechts}, {Johansen}, \& {Liu}}]{liu2019}
{Liu}, B., {Lambrechts}, M., {Johansen}, A., \& {Liu}, F. 2019, \aap, 632, A7

\bibitem[{{Mawet} {et~al.}(2014){Mawet}, {Milli}, {Wahhaj}, {Pelat}, {Absil}, {Delacroix}, {Boccaletti}, {Kasper}, {Kenworthy}, {Marois}, {Mennesson}, \& {Pueyo}}]{mawet2014}
{Mawet}, D., {Milli}, J., {Wahhaj}, Z., {et~al.} 2014, \apj, 792, 97

\bibitem[{{McElwain} {et~al.}(2023){McElwain}, {Feinberg}, {Perrin}, {Clampin}, {Mountain}, {Lallo}, {Lajoie}, {Kimble}, {Bowers}, {Stark}, \& et~al.}]{mcelwain2023}
{McElwain}, M.~W., {Feinberg}, L.~D., {Perrin}, M.~D., {et~al.} 2023, \pasp, 135, 058001

\bibitem[{{Meech} \& {Raymond}(2020)}]{meech2020}
{Meech}, K. \& {Raymond}, S.~N. 2020, in Planetary Astrobiology, ed. V.~S. {Meadows}, G.~N. {Arney}, B.~E. {Schmidt}, \& D.~J. {Des Marais} (University of Arizona Press), 325

\bibitem[{{Mistry} {et~al.}(2024){Mistry}, {Prasad}, {Maity}, {Pathak}, {Gharat}, {Lekkas}, {Bhattarai}, {Kumar}, {Lissauer}, {Twicken}, \& et~al.}]{mistry2024}
{Mistry}, P., {Prasad}, A., {Maity}, M., {et~al.} 2024, \pasa, 41, e030

\bibitem[{{Morbidelli} {et~al.}(2000){Morbidelli}, {Chambers}, {Lunine}, {Petit}, {Robert}, {Valsecchi}, \& {Cyr}}]{morbidelli2000}
{Morbidelli}, A., {Chambers}, J., {Lunine}, J.~I., {et~al.} 2000, Meteorit. Planet. Sci., 35, 1309

\bibitem[{{O'Brien} {et~al.}(2018){O'Brien}, {Izidoro}, {Jacobson}, {Raymond}, \& {Rubie}}]{obrien2018}
{O'Brien}, D.~P., {Izidoro}, A., {Jacobson}, S.~A., {Raymond}, S.~N., \& {Rubie}, D.~C. 2018, \ssr, 214, 47

\bibitem[{{Pan} {et~al.}(2024){Pan}, {Liu}, {Johansen}, {Ogihara}, {Wang}, {Ji}, {Wang}, {Feng}, \& {Ribas}}]{pan2024}
{Pan}, M., {Liu}, B., {Johansen}, A., {et~al.} 2024, \aap, 682, A89

\bibitem[{{Pass} {et~al.}(2025){Pass}, {Charbonneau}, \& {Vanderburg}}]{pass2025}
{Pass}, E.~K., {Charbonneau}, D., \& {Vanderburg}, A. 2025, \apjl, 986, L3

\bibitem[{{Pepe} {et~al.}(2021){Pepe}, {Cristiani}, {Rebolo}, {Santos}, {Dekker}, {Cabral}, {Di Marcantonio}, {Figueira}, {Lo Curto}, {Lovis}, {Mayor}, {M{\'e}gevand}, {Molaro}, {Riva}, {Zapatero Osorio}, {Amate}, {Manescau}, {Pasquini}, {Zerbi}, {Adibekyan}, {Abreu}, {Affolter}, {Alibert}, {Aliverti}, {Allart}, {Allende Prieto}, {{\'A}lvarez}, {Alves}, {Avila}, {Baldini}, {Bandy}, {Barros}, {Benz}, {Bianco}, {Borsa}, {Bourrier}, {Bouchy}, {Broeg}, {Calderone}, {Cirami}, {Coelho}, {Conconi}, {Coretti}, {Cumani}, {Cupani}, {D'Odorico}, {Damasso}, {Deiries}, {Delabre}, {Demangeon}, {Dumusque}, {Ehrenreich}, {Faria}, {Fragoso}, {Genolet}, {Genoni}, {G{\'e}nova Santos}, {Gonz{\'a}lez Hern{\'a}ndez}, {Hughes}, {Iwert}, {Kerber}, {Knudstrup}, {Landoni}, {Lavie}, {Lillo-Box}, {Lizon}, {Maire}, {Martins}, {Mehner}, {Micela}, {Modigliani}, {Monteiro}, {Monteiro}, {Moschetti}, {Murphy}, {Nunes}, {Oggioni}, {Oliveira}, {Oshagh}, {Pall{\'e}}, {Pariani}, {Poretti}, {Rasilla}, {Rebord{\~a}o}, {Redaelli}, {Santana Tschudi},
  {Santin}, {Santos}, {S{\'e}gransan}, {Schmidt}, {Segovia}, {Sosnowska}, {Sozzetti}, {Sousa}, {Span{\`o}}, {Su{\'a}rez Mascare{\~n}o}, {Tabernero}, {Tenegi}, {Udry}, \& {Zanutta}}]{expresso}
{Pepe}, F., {Cristiani}, S., {Rebolo}, R., {et~al.} 2021, \aap, 645, A96

\bibitem[{{Perrin} {et~al.}(2014){Perrin}, {Sivaramakrishnan}, {Lajoie}, {Elliott}, {Pueyo}, {Ravindranath}, \& {Albert}}]{stpsf}
{Perrin}, M.~D., {Sivaramakrishnan}, A., {Lajoie}, C.-P., {et~al.} 2014, in Society of Photo-Optical Instrumentation Engineers (SPIE) Conference Series, Vol. 9143, Space Telescopes and Instrumentation 2014: Optical, Infrared, and Millimeter Wave, ed. J.~M. {Oschmann}, Jr., M.~{Clampin}, G.~G. {Fazio}, \& H.~A. {MacEwen}, 91433X

\bibitem[{{Philipot} {et~al.}(2023{\natexlab{a}}){Philipot}, {Lagrange}, {Kiefer}, {Rubini}, {Delorme}, \& {Chomez}}]{emceefit_philipot2}
{Philipot}, F., {Lagrange}, A.-M., {Kiefer}, F., {et~al.} 2023{\natexlab{a}}, \aap, 678, A107

\bibitem[{{Philipot} {et~al.}(2023{\natexlab{b}}){Philipot}, {Lagrange}, {Rubini}, {Kiefer}, \& {Chomez}}]{emceefit_philipot1}
{Philipot}, F., {Lagrange}, A.-M., {Rubini}, P., {Kiefer}, F., \& {Chomez}, A. 2023{\natexlab{b}}, \aap, 670, A65

\bibitem[{{Phillips} {et~al.}(2020){Phillips}, {Tremblin}, {Baraffe}, {Chabrier}, {Allard}, {Spiegelman}, {Goyal}, {Drummond}, \& {H{\'e}brard}}]{atmo}
{Phillips}, M.~W., {Tremblin}, P., {Baraffe}, I., {et~al.} 2020, \aap, 637, A38

\bibitem[{{Piaulet-Ghorayeb} {et~al.}(2025){Piaulet-Ghorayeb}, {Benneke}, {Turbet}, {Moore}, {Roy}, {Lim}, {Doyon}, {Fauchez}, {Albert}, {Radica}, \& et~al.}]{piaulet2025}
{Piaulet-Ghorayeb}, C., {Benneke}, B., {Turbet}, M., {et~al.} 2025, \apj, 989, 181

\bibitem[{{Radcliffe} {et~al.}(2026){Radcliffe}, {Charnay}, {Lagrange}, {Kiefer}, {B{\'e}zard}, {Petrus}, {Palma-Bifani}, {Ravet}, {Leconte}, \& {Marleau}}]{exorem}
{Radcliffe}, A., {Charnay}, B., {Lagrange}, A.-M., {et~al.} 2026, \aap, 711, A257

\bibitem[{Raymond \& Izidoro(2017)}]{raymond2017}
Raymond, S.~N. \& Izidoro, A. 2017, Icarus, 297, 134–148

\bibitem[{{Raymond} {et~al.}(2007){Raymond}, {Quinn}, \& {Lunine}}]{raymond2006}
{Raymond}, S.~N., {Quinn}, T., \& {Lunine}, J.~I. 2007, Astrobiology, 7, 66

\bibitem[{Redfield {et~al.}(2024)Redfield, Batalha, Benneke, Biller, Espinoza, France, Konopacky, Kreidberg, Rauscher, \& Sing}]{rockyworlds}
Redfield, S., Batalha, N., Benneke, B., {et~al.} 2024, Report of the Working Group on Strategic Exoplanet Initiatives with HST and JWST

\bibitem[{{Ressler} {et~al.}(2015){Ressler}, {Sukhatme}, {Franklin}, {Mahoney}, {Thelen}, {Bouchet}, {Colbert}, {Cracraft}, {Dicken}, {Gastaud}, {Goodson}, {Eccleston}, {Moreau}, {Rieke}, \& {Schneider}}]{ressler2015}
{Ressler}, M.~E., {Sukhatme}, K.~G., {Franklin}, B.~R., {et~al.} 2015, \pasp, 127, 675

\bibitem[{{Reyl{\'e}} {et~al.}(2021){Reyl{\'e}}, {Jardine}, {Fouqu{\'e}}, {Caballero}, {Smart}, \& {Sozzetti}}]{reyle2021}
{Reyl{\'e}}, C., {Jardine}, K., {Fouqu{\'e}}, P., {et~al.} 2021, \aap, 650, A201

\bibitem[{{Ribas} {et~al.}(2023){Ribas}, {Reiners}, {Zechmeister}, {Caballero}, {Morales}, {Sabotta}, {Baroch}, {Amado}, {Quirrenbach}, {Abril}, {Aceituno}, {Anglada-Escud{\'e}}, {Azzaro}, {Barrado}, {B{\'e}jar}, {Ben{\'\i}tez de Haro}, {Bergond}, {Bluhm}, {Calvo Ortega}, {Cardona Guill{\'e}n}, {Chaturvedi}, {Cifuentes}, {Colom{\'e}}, {Cont}, {Cort{\'e}s-Contreras}, {Czesla}, {D{\'\i}ez-Alonso}, {Dreizler}, {Duque-Arribas}, {Espinoza}, {Fern{\'a}ndez}, {Fuhrmeister}, {Galad{\'\i}-Enr{\'\i}quez}, {Garc{\'\i}a-L{\'o}pez}, {Gonz{\'a}lez-{\'A}lvarez}, {Gonz{\'a}lez Hern{\'a}ndez}, {Guenther}, {de Guindos}, {Hatzes}, {Henning}, {Herrero}, {Hintz}, {Huelmo}, {Jeffers}, {Johnson}, {de Juan}, {Kaminski}, {Kemmer}, {Khaimova}, {Khalafinejad}, {Kossakowski}, {K{\"u}rster}, {Labarga}, {Lafarga}, {Lalitha}, {Lamp{\'o}n}, {Lillo-Box}, {Lodieu}, {L{\'o}pez Gonz{\'a}lez}, {L{\'o}pez-Puertas}, {Luque}, {Mag{\'a}n}, {Mancini}, {Marfil}, {Mart{\'\i}n}, {Mart{\'\i}n-Ruiz}, {Molaverdikhani}, {Montes}, {Nagel}, {Nortmann},
  {Nowak}, {Pall{\'e}}, {Passegger}, {Pavlov}, {Pedraz}, {Perdelwitz}, {Perger}, {Ram{\'o}n-Ballesta}, {Reffert}, {Revilla}, {Rodr{\'\i}guez}, {Rodr{\'\i}guez-L{\'o}pez}, {Sadegi}, {S{\'a}nchez Carrasco}, {S{\'a}nchez-L{\'o}pez}, {Sanz-Forcada}, {Sch{\"a}fer}, {Schlecker}, {Schmitt}, {Sch{\"o}fer}, {Schweitzer}, {Seifert}, {Shan}, {Skrzypinski}, {Solano}, {Stahl}, {Stangret}, {Stock}, {St{\"u}rmer}, {Tabernero}, {Tal-Or}, {Trifonov}, {Vanaverbeke}, {Yan}, \& {Zapatero Osorio}}]{carmenes}
{Ribas}, I., {Reiners}, A., {Zechmeister}, M., {et~al.} 2023, \aap, 670, A139

\bibitem[{{Ruffio} {et~al.}(2018){Ruffio}, {Mawet}, {Czekala}, {Macintosh}, {De Rosa}, {Ruane}, {Bottom}, {Pueyo}, {Wang}, {Hirsch}, \& et~al.}]{ruffio2018}
{Ruffio}, J.-B., {Mawet}, D., {Czekala}, I., {et~al.} 2018, \aj, 156, 196

\bibitem[{{Sabotta} {et~al.}(2021){Sabotta}, {Schlecker}, {Chaturvedi}, {Guenther}, {Mu{\~n}oz Rodr{\'\i}guez}, {Mu{\~n}oz S{\'a}nchez}, {Caballero}, {Shan}, {Reffert}, {Ribas}, \& et~al.}]{carmenes71}
{Sabotta}, S., {Schlecker}, M., {Chaturvedi}, P., {et~al.} 2021, \aap, 653, A114

\bibitem[{Satterthwaite(1946)}]{satterthwaite1946}
Satterthwaite, F.~E. 1946, Biometrics Bulletin, 2, 110

\bibitem[{{Schlecker} {et~al.}(2022){Schlecker}, {Burn}, {Sabotta}, {Seifert}, {Henning}, {Emsenhuber}, {Mordasini}, {Reffert}, {Shan}, \& {Klahr}}]{schlecker2022}
{Schlecker}, M., {Burn}, R., {Sabotta}, S., {et~al.} 2022, \aap, 664, A180

\bibitem[{{Soto} {et~al.}(2021){Soto}, {Anglada-Escud{\'e}}, {Dreizler}, {Molaverdikhani}, {Kemmer}, {Rodr{\'\i}guez-L{\'o}pez}, {Lillo-Box}, {Pall{\'e}}, {Espinoza}, {Caballero}, \& et~al.}]{soto2021}
{Soto}, M.~G., {Anglada-Escud{\'e}}, G., {Dreizler}, S., {et~al.} 2021, \aap, 649, A144

\bibitem[{{Soummer} {et~al.}(2012){Soummer}, {Pueyo}, \& {Larkin}}]{soummer2012}
{Soummer}, R., {Pueyo}, L., \& {Larkin}, J. 2012, \apjl, 755, L28

\bibitem[{{Thompson} {et~al.}(2026){Thompson}, {Bouchard-C{\^o}t{\'e}}, {Blakely}, {Campbell}, {Speedie}, {Van Zandt}, {Franson}, {Xuan}, {Johnstone}, {Turtelboom}, \& et~al.}]{thompson2026}
{Thompson}, W., {Bouchard-C{\^o}t{\'e}}, A., {Blakely}, D., {et~al.} 2026, arXiv e-prints, arXiv:2611.12881

\bibitem[{{Todorov} {et~al.}(2010){Todorov}, {Luhman}, \& {McLeod}}]{todorov2010}
{Todorov}, K., {Luhman}, K.~L., \& {McLeod}, K.~K. 2010, \apjl, 714, L84

\bibitem[{{Tremaine}(1993)}]{tremaine1993}
{Tremaine}, S. 1993, in Astronomical Society of the Pacific Conference Series, Vol.~36, Planets Around Pulsars, ed. J.~A. {Phillips}, S.~E. {Thorsett}, \& S.~R. {Kulkarni}, 335--344

\bibitem[{{Trifonov} {et~al.}(2020){Trifonov}, {Tal-Or}, {Zechmeister}, {Kaminski}, {Zucker}, \& {Mazeh}}]{harps}
{Trifonov}, T., {Tal-Or}, L., {Zechmeister}, M., {et~al.} 2020, \aap, 636, A74

\bibitem[{{Van Eylen} {et~al.}(2021){Van Eylen}, {Astudillo-Defru}, {Bonfils}, {Livingston}, {Hirano}, {Luque}, {Lam}, {Justesen}, {Winn}, {Gandolfi}, \& et~al.}]{vaneylen2021}
{Van Eylen}, V., {Astudillo-Defru}, N., {Bonfils}, X., {et~al.} 2021, \mnras, 507, 2154

\bibitem[{{Walsh} {et~al.}(2011){Walsh}, {Morbidelli}, {Raymond}, {O'Brien}, \& {Mandell}}]{walsh2011}
{Walsh}, K.~J., {Morbidelli}, A., {Raymond}, S.~N., {O'Brien}, D.~P., \& {Mandell}, A.~M. 2011, \nat, 475, 206

\bibitem[{{Wilkinson} {et~al.}(2026){Wilkinson}, {Wehrung-Montpezat}, {Charnay}, {M{\^a}lin}, {Delaye}, {Lagrange}, {Squicciarini}, {Mazoyer}, {Mazevet}, \& {Perrier}}]{wilkinson2026}
{Wilkinson}, C., {Wehrung-Montpezat}, J., {Charnay}, B., {et~al.} 2026, \aap, 714, A315

\bibitem[{{Wisdom} \& {Holman}(1991)}]{wisdom1991}
{Wisdom}, J. \& {Holman}, M. 1991, \aj, 102, 1528

\bibitem[{{Wright} {et~al.}(2023){Wright}, {Rieke}, {Glasse}, {Ressler}, {Garc{\'\i}a Mar{\'\i}n}, {Aguilar}, {Alberts}, {{\'A}lvarez-M{\'a}rquez}, {Argyriou}, {Banks}, \& et~al.}]{wright2023}
{Wright}, G.~S., {Rieke}, G.~H., {Glasse}, A., {et~al.} 2023, \pasp, 135, 048003

\bibitem[{{Zahnle} \& {Catling}(2017)}]{zahnle2017}
{Zahnle}, K.~J. \& {Catling}, D.~C. 2017, \apj, 843, 122

\end{thebibliography}

\appendix
\nolinenumbers

% -------------------- %
% !-- Appendix Obs --! %
% -------------------- %

\section{Observations}
\label{app:obs_table}

\begin{table*}
\caption{Summary of the JWST/MIRI F1500W observations used in this work.}
\label{tab:jwst-obs}
\centering
\begin{tabular}{lccccccc}
\hline\hline
\noalign{\smallskip}
Target & PID & Obs. & Date & Subarray & $N_{\mathrm{grp}}$ & Last group & Exp. time \\
       &     &      & (UTC) &          &                    &            & (s) \\
\hline
\noalign{\smallskip}
LHS 1478 & 3730 & 13 & 2023-11-18 & SUB256 & 39 & 29 & 11549 \\
TRAPPIST-1 & 3077 & 1 & 2023-11-22 & BRIGHTSKY & 45 & 39 & 138235 \\
TRAPPIST-1 & 3077 & 2 & 2023-11-24 & BRIGHTSKY & 45 & 39 & 74152 \\
LHS 1140 & 3730 & 10 & 2023-11-27 & SUB256 & 36 & 25 & 13985 \\
TOI-1468 & 3730 & 16 & 2023-11-29 & SUB256 & 31 & 27 & 13878 \\
TOI-1468 & 3730 & 17 & 2023-12-01 & SUB256 & 31 & 27 & 13878 \\
TOI-1468 & 3730 & 18 & 2024-01-17 & SUB256 & 31 & 27 & 13878 \\
LHS 1478 & 3730 & 12 & 2024-01-20 & SUB256 & 39 & 29 & 11549 \\
L 231-32 & 3730 & 22 & 2024-01-31 & SUB256 & 25 & 21 & 15738 \\
L 98-59 & 3730 & 8 & 2024-02-03 & SUB128 & 23 & 17 & 13125 \\
L 231-32 & 3730 & 21 & 2024-02-07 & SUB256 & 25 & 21 & 15738 \\
L 231-32 & 3730 & 20 & 2024-02-10 & SUB256 & 25 & 21 & 15738 \\
L 231-32 & 3730 & 19 & 2024-02-17 & SUB256 & 25 & 21 & 15738 \\
GJ 3473 & 3730 & 1 & 2024-03-12 & SUB256 & 39 & 37 & 12184 \\
GJ 3473 & 3730 & 2 & 2024-03-13 & SUB256 & 39 & 37 & 12184 \\
GJ 3473 & 3730 & 4 & 2024-03-30 & SUB256 & 39 & 37 & 12184 \\
LTT 3780 & 3730 & 15 & 2024-05-04 & SUB256 & 22 & 20 & 11828 \\
LTT 3780 & 3730 & 14 & 2024-05-05 & SUB256 & 22 & 20 & 11828 \\
LHS 1140 & 3730 & 9 & 2024-07-07 & SUB256 & 36 & 25 & 13985 \\
LHS 1140 & 3730 & 11 & 2024-07-19 & SUB256 & 36 & 25 & 13985 \\
GJ 3473 & 3730 & 29 & 2024-10-20 & SUB256 & 39 & 37 & 12184 \\
GJ 3929 & 9235 & 1 & 2025-07-08 & SUB128 & 47 & 46 & 19353 \\
GJ 3929 & 9235 & 2 & 2025-07-31 & SUB128 & 47 & 46 & 22073 \\
GJ 3929 & 9235 & 3 & 2026-01-30 & SUB128 & 47 & 46 & 22233 \\
GJ 3929 & 9235 & 4 & 2026-02-10 & SUB128 & 47 & 46 & 17027 \\
GJ 3929 & 9235 & 5 & 2026-02-10 & SUB128 & 47 & 46 & 9354 \\
TOI-771 & 12656 & 1 & 2026-06-05 & BRIGHTSKY & 39 & 35 & 17166 \\
TOI-771 & 12656 & 2 & 2026-06-12 & BRIGHTSKY & 39 & 35 & 17201 \\
TOI-771 & 12656 & 3 & 2026-06-21 & BRIGHTSKY & 39 & 35 & 17893 \\
LHS 1140 & 12498 & 1 & 2026-07-10 & SUB256 & 47 & 25 & 31514 \\
TOI-771 & 12656 & 4 & 2026-08-02 & BRIGHTSKY & 39 & 35 & 17132 \\
LHS 1140 & 12498 & 2 & 2026-08-04 & SUB256 & 47 & 25 & 31514 \\
\hline
\noalign{\smallskip}
\end{tabular}
\tablefoot{
All observations were acquired with the MIRI imager in the F1500W filter using the \texttt{FASTR1} readout pattern, and are ordered chronologically. Program IDs correspond to the Hot Rocks GO survey (PID~3730), the Rocky Worlds DDT program (PIDs~9235, 12498, and 12656), and TRAPPIST-1 observations (PID~3077). $N_{\mathrm{grp}}$ is the total number of groups per integration, and ``Last group'' gives the final group retained for the ramp fit step to mitigate the brighter-fatter effect (Sect.~\ref{sec:mitigation}). Exposure time denotes the total on-source exposure time prior to ramp truncation. Science targets and PSF-only reference stars are distinguished in Table~\ref{tab:targets}.
}
\end{table*}

\begin{table*}
\caption{Summary of the archival radial velocity datasets used in this work.}
\label{tab:rv-obs}
\centering
\begin{tabular}{llcccc}
\hline\hline
\noalign{\smallskip}
Target & Instrument & $N_{\mathrm{RV}}$ & $\Delta T$ & $\mathrm{RMS}_{\mathrm{RV}}$ & $\bar{\sigma}_{\mathrm{RV}}$ \\
       &            &                   & (yr)       & ($\mathrm{m\,s^{-1}}$)                & ($\mathrm{m\,s^{-1}}$)                \\
\noalign{\smallskip}\hline\noalign{\smallskip}
\object{GJ 3473}  & CARMENES   &  59 & 0.79 & 4.26 & 2.00 \\
\object{L 98-59}  & HARPS    & 162 & 0.53 & 4.14 & 2.33 \\
\object{LHS 1140} & HARPS    & 291 & 4.04 & 9.01 & 4.91 \\
\object{LHS 1478} & CARMENES   &  57 & 0.72 & 4.05 & 2.57 \\
\object{TOI-1468} & CARMENES   &  50 & 0.22 & 4.54 & 1.92 \\
\object{TOI-771}  & ESPRESSO &  31 & 0.26 & 4.06 & 0.65 \\
\noalign{\smallskip}\hline
\end{tabular}
\tablefoot{
$N_{\mathrm{RV}}$ is the number of RV measurements, $\Delta T$ is the total time baseline, $\mathrm{RMS}_{\mathrm{RV}}$ is the standard deviation of the raw RV time series (without subtracting known inner planets), and $\bar{\sigma}_{\mathrm{RV}}$ is the mean single-measurement RV uncertainty.
}
\end{table*}

% -------------------- %
% !-- Appendix Sym --! %
% -------------------- %

\section{Expected symmetry of residual speckle noise}
\label{app:symmetry}

To evaluate the impact of wavefront errors on the final residuals, we consider an on-axis plane wave from a point source:
\begin{equation*}
    E_s(\vec{r}) = E_0,
\end{equation*}
where $E_0$ is the incident electric field at the aperture. Without loss of generality, we assume $E_0 \in \mathbb{R}$. 
Propagating through the aperture and introducing wavefront errors, the electric field in the pupil plane is:
\begin{equation}
    E_p(\vec{r}) = E_0 P(\vec{r}) e^{i \phi(\vec{r})},
    \label{eq:app:wfe-pupil}
\end{equation}
where $P(\vec{r}) \in \mathbb{R}$ is the binary aperture mask function and $\phi(\vec{r}) = \frac{2 \pi}{\lambda}\mathrm{OPD}(\vec{r}) \in \mathbb{R}$ is the phase aberration introduced by the wavefront error $\mathrm{OPD}(\vec{r})$. For MIRI, typical values are $\mathrm{OPD}_\mathrm{rms} \approx 100\, \mathrm{nm}$ \citep{boccaletti2022, mcelwain2023} and $\lambda \approx 15 \, \mathrm{\mu m}$, yielding $\phi \approx 0.04 \,\mathrm{rad}$. A second-order Taylor expansion of the electric field in Eq.~\ref{eq:app:wfe-pupil} gives:

\begin{equation}
    E_p(\vec{r}) \approx E_0 P(\vec{r}) \left(
        1 + i \phi - \frac{\phi^2}{2}
    \right).
\end{equation}
Applying the Fourier transform $\mathcal{F}$ as the optical propagation operator, the electric field in the focal plane reads:
\begin{equation*}
    \hat{E}_f(\vec{\theta}) = \mathcal{F}\left\{ E_p(\vec{r})\right\} = \hat{E}^{(0)}(\vec{\theta}) + i\hat{E}^{(1)}(\vec{\theta}) + \hat{E}^{(2)}(\vec{\theta}),
\end{equation*}
corresponding to the successive expansion orders $E_p^{(0)}(\vec{r}) = E_0 P(\vec{r})$, $E_p^{(1)}(\vec{r}) = E_0 P(\vec{r}) \phi$, and $E_p^{(2)}(\vec{r}) = - E_0 P(\vec{r}) \frac{\phi^2}{2}$. Because $E_p^{(i)}(\vec{r}) \in \mathbb{R}$ for all $i$, the Hermitian symmetry of the Fourier transform imposes:
\begin{equation}
    \forall i: \hat{E}^{(i)}(-\vec{\theta}) = \hat{E}^{(i)*}(\vec{\theta}).
    \label{eq:app:fft_sym}
\end{equation}
The resulting intensity in the focal plane, defined as $I(\vec{\theta}) = \hat{E}_f\hat{E}_f^*$, is then computed as:
\begin{align*}
    I(\vec{\theta}) &= \hat{E}_f\hat{E}_f^*\\
      &= \left(
        \hat{E}^{(0)} + i \hat{E}^{(1)} + \hat{E}^{(2)}
      \right) \left(
        \hat{E}^{(0)*} - i \hat{E}^{(1)*} + \hat{E}^{(2)*}
      \right)\\
      &= \hat{E}^{(0)}\hat{E}^{(0)*} + \hat{E}^{(1)}\hat{E}^{(1)*}
      + \hat{E}^{(0)}\hat{E}^{(2)*} +  \hat{E}^{(0)*}\hat{E}^{(2)}\\
      &\quad+i \left(
        \hat{E}^{(1)}\hat{E}^{(0)*}
        - \hat{E}^{(1)*}\hat{E}^{(0)}
      \right) +\text{higher-order terms}\\
      &= I^{(0)}(\vec{\theta}) + I^{(1)}(\vec{\theta}) + I^{(2)}(\vec{\theta}) +\text{higher-order terms}
\end{align*}
where $I^{(0)}(\vec{\theta}) = \hat{E}^{(0)}\hat{E}^{(0)*}$, $I^{(1)}(\phi, \vec{\theta}) = i \left(\hat{E}^{(1)}\hat{E}^{(0)*} - \hat{E}^{(1)*}\hat{E}^{(0)} \right)$, and $I^{(2)}(\phi, \vec{\theta}) = \hat{E}^{(1)}\hat{E}^{(1)*} + \hat{E}^{(0)}\hat{E}^{(2)*} +  \hat{E}^{(0)*}\hat{E}^{(2)}$. Following Eq.~\ref{eq:app:fft_sym}, these intensity components exhibit specific symmetries:
\begin{align*}
    I^{(1)}(\vec{\theta}) &= -I^{(1)}(-\vec{\theta})\\
    I^{(2)}(\vec{\theta}) &= I^{(2)}(-\vec{\theta})
\end{align*}

\noindent
Consequently, the residual intensity $\Delta I(\vec{\theta})$ obtained by subtracting two observations with distinct wavefront errors, $\phi_1$ and $\phi_2$, is:
\begin{equation*} 
    \Delta I(\vec{\theta}) = \left(
        I^{(1)}(\phi_1, \vec{\theta}) - I^{(1)}(\phi_2, \vec{\theta}) 
    \right) + \left(
        I^{(2)}(\phi_1, \vec{\theta}) - I^{(2)}(\phi_2, \vec{\theta}) 
    \right),
\end{equation*}
because the zeroth-order term $I^{(0)}$ is independent of $\phi$ and perfectly cancels. By adding a $180^\circ$-rotated copy of the residuals to itself, as performed in this study, we obtain:
\begin{equation}
    \Delta I(\vec{\theta}) + \Delta I(-\vec{\theta}) = 2 \left(I^{(2)}(\phi_1, \vec{\theta}) - I^{(2)}(\phi_2, \vec{\theta}) \right).
\end{equation}
This operation effectively removes the first-order wavefront errors, significantly reducing residual speckle noise.

While this step is atypical for standard direct imaging sequences, it is strictly necessary here to compensate for the temporal baseline between the target and reference observations. The remaining second-order wavefront errors are not discernible in the final residuals, as they fall below the dominant detector noise floor discussed in Appendix~\ref{app:detnoise}.

Figure~\ref{fig:app:speckles-sym-no-sym} shows the improvement in sensitivity of JWST observations with this speckle mitigation scheme. Without speckle mitigation, computing the signal-to-noise ratio as defined in Sect.~\ref{sec:snr} yields false detections, as the true uncertainty on the signal estimator is strongly underestimated, as it does not take into account pixel-to-pixel positive correlations introduced by speckle noise.

\begin{figure}
    \centering
    \includegraphics[width=1\linewidth]{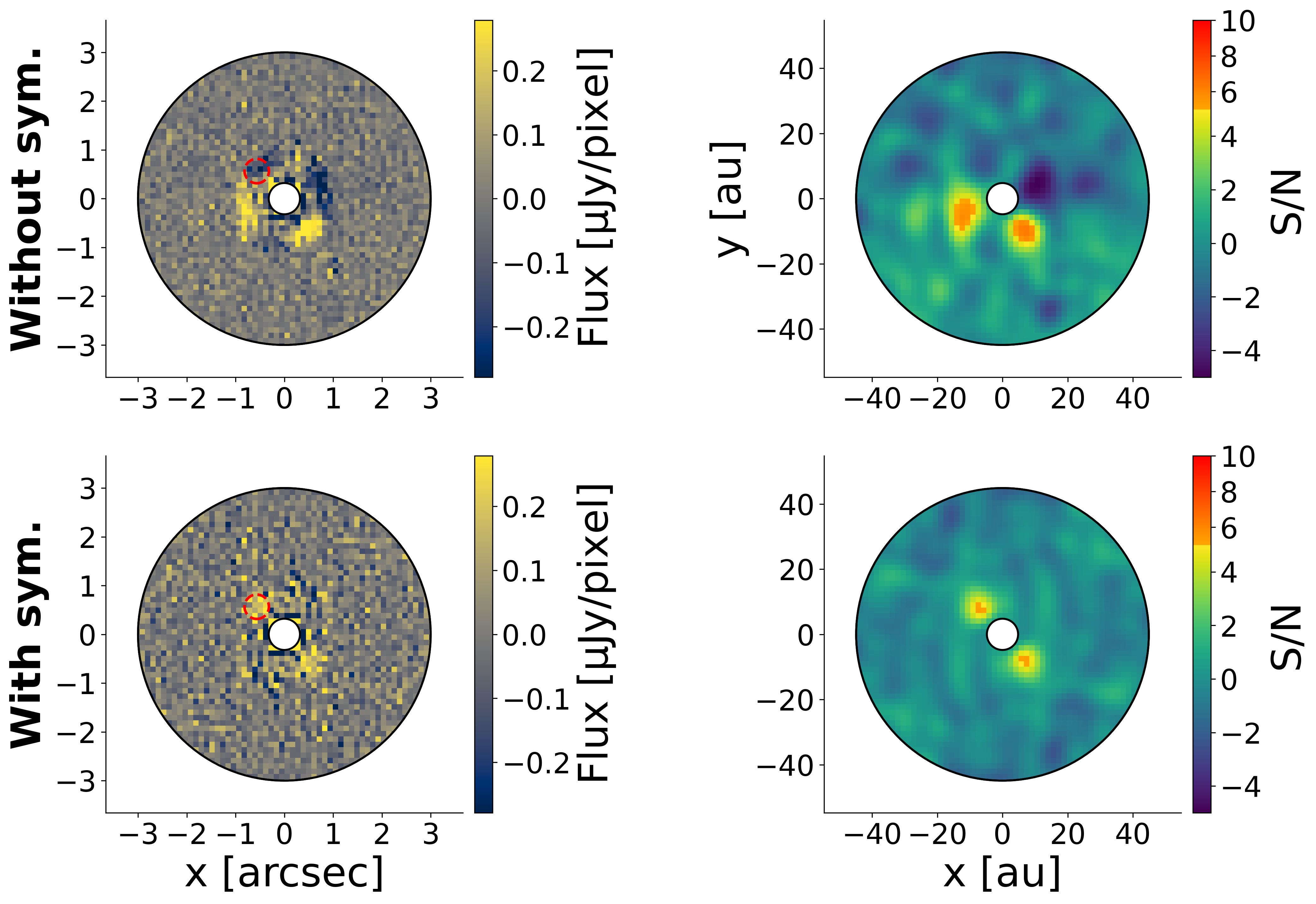}
    \caption{Impact of speckle removal through symmetrization of the residuals. \textit{Left}: residuals with and without symmetry. The red circle indicates the position where a $5\,{M_\mathrm{Jup}}$, $5\,\mathrm{Gyr}$-old companion was injected at $0.8\arcsec$ in \mbox{\object{LHS 1140}} residuals. \textit{Right}: $S/N$ map computed using the statistical framework developed in Sect.~\ref{sec:snr}.
    }
    \label{fig:app:speckles-sym-no-sym}
\end{figure}

We note that constructing the reference PSF via a weighted sum or multi-linear combination of reference images preserves this spatial symmetry, ensuring the continued validity of this processing step.

% ------------------------- %
% !-- App. Small Sample --! %
% ------------------------- %

\section{Beyond the fundamental limitations set by small-sample statistics}
\label{app:small-sample}

We make the hypothesis that the pixels of the residual image all follow independent, zero-mean normal distributions with variance $\sigma^2(r)$, with $r$ the pixel's coordinates. We recall the definition of the signal estimator from Eq.~\ref{eq:signal}: $\vec{\hat{S}} = \vec{k} \star \frac{\vec{x}}{\vec{v}}$ with $\vec{k}$ the signal kernel, $\vec{v}$ the inverse weight map and $\vec{x}$ the residual image.

We consider $\hat{\sigma}^2(r)$ an estimation of $\sigma^2(r)$ based on a number $N(r)$ of independent Gaussian samples. Then:
\begin{equation}
    \frac{\nu(r) \hat{\sigma}^2(r)}{\sigma^2(r)} \sim \chi^2_{\nu(r)},
    \label{eq:app:per-pix-chi2}
\end{equation}
where $\nu(r) = N(r) - 1$. We define:
\begin{equation}
    K(r, u) = \frac{k^2(u-r)}{v^2(u)}.
\end{equation}
Thus the empirical variance of the signal estimator reads
\begin{equation}
    \hat{\sigma}_S^2(r) = \sum_u K(r, u) \hat{\sigma}^2(u).
\end{equation}
We wish to know the statistical distribution of $\hat{\sigma}_S^2(r)$ as in Eq.~\ref{eq:app:per-pix-chi2}. However, in general, a sum of $\chi^2$ distributions is not a $\chi^2$ distribution. We make the hypothesis that it can be approximated as one:
\begin{equation}
    \hat{\sigma}_S^2(r) \approx \sigma_S^2(r) \frac{\chi^2_{\nu_{\mathrm{eff}}(r)}}{\nu_{\mathrm{eff}}(r)}
    \label{eq:app:signal-chi2}
\end{equation}
If the $\hat{\sigma}^2(u)$ were mutually independent, the expression for $\nu_{\mathrm{eff}}$ would be given by the Welch-Satterthwaite equation \citep{satterthwaite1946}:
\begin{equation}
    \nu_{\mathrm{eff}}(r) = \frac{\left(\sum_u K(r, u) \hat{\sigma}^2(u)\right)^2}{\sum_u K(r, u) ^2\frac{\hat{\sigma}^4(u)}{\nu(u)}}.
\end{equation}

In practice however, the $\hat{\sigma}(u)$ are obtained from standard deviations in azimuthal bins, which makes two estimates $\hat{\sigma}(u), \hat{\sigma}(u')$ 100\% correlated if $u$ and $u'$ belong to the same azimuthal bin.

We consider a partition $G$ of the image (for instance disjoint annuli bins). Similarly to \citet{satterthwaite1946}, we consider Eq.~\ref{eq:app:signal-chi2} and derive $\nu_{\mathrm{eff}}$ by matching the first two moments of both sides. One gets:
\begin{equation}
    \nu_{\mathrm{eff}}(r) = \frac{\left(\sum_{g \in G} K_g(r) \hat{\sigma}_g^2\right)^2}{\sum_{g \in G} K_g(r)^2 \frac{\hat{\sigma}_g^4}{\nu_g}}
    \label{eq:app:nueff-r}
\end{equation}
where $K_g(r) = \sum_{u \in g} K(r,u)$, $\nu_g = N_g - 1$, $N_g$ the number of independent pixels in bin $g$ and $\hat{\sigma}_g$ the standard deviation in bin $g$. Equation~\ref{eq:app:nueff-r} can be rewritten with cross-correlations as follows:
\begin{equation}
    \vec{\nu}_{\mathrm{eff}} = \frac{
        \left( \vec{k}^2 \star \frac{\vec{\hat{\sigma}}^2}{\vec{v}^2} \right)^2
    }{
        \sum_{g \in G} \left[ \vec{k}^2 \star \left(
            \frac{\hat{\sigma}_g^2}{\sqrt{\nu_g}} \frac{\mathbb{I}_g}{\vec{v}^2}
        \right)\right]^2
    }
    \label{eq:app:nueff}
\end{equation}
with $\mathbb{I}_g$ the indicator function of bin $g$.

\begin{figure}
    \centering
    \includegraphics[width=1\linewidth]{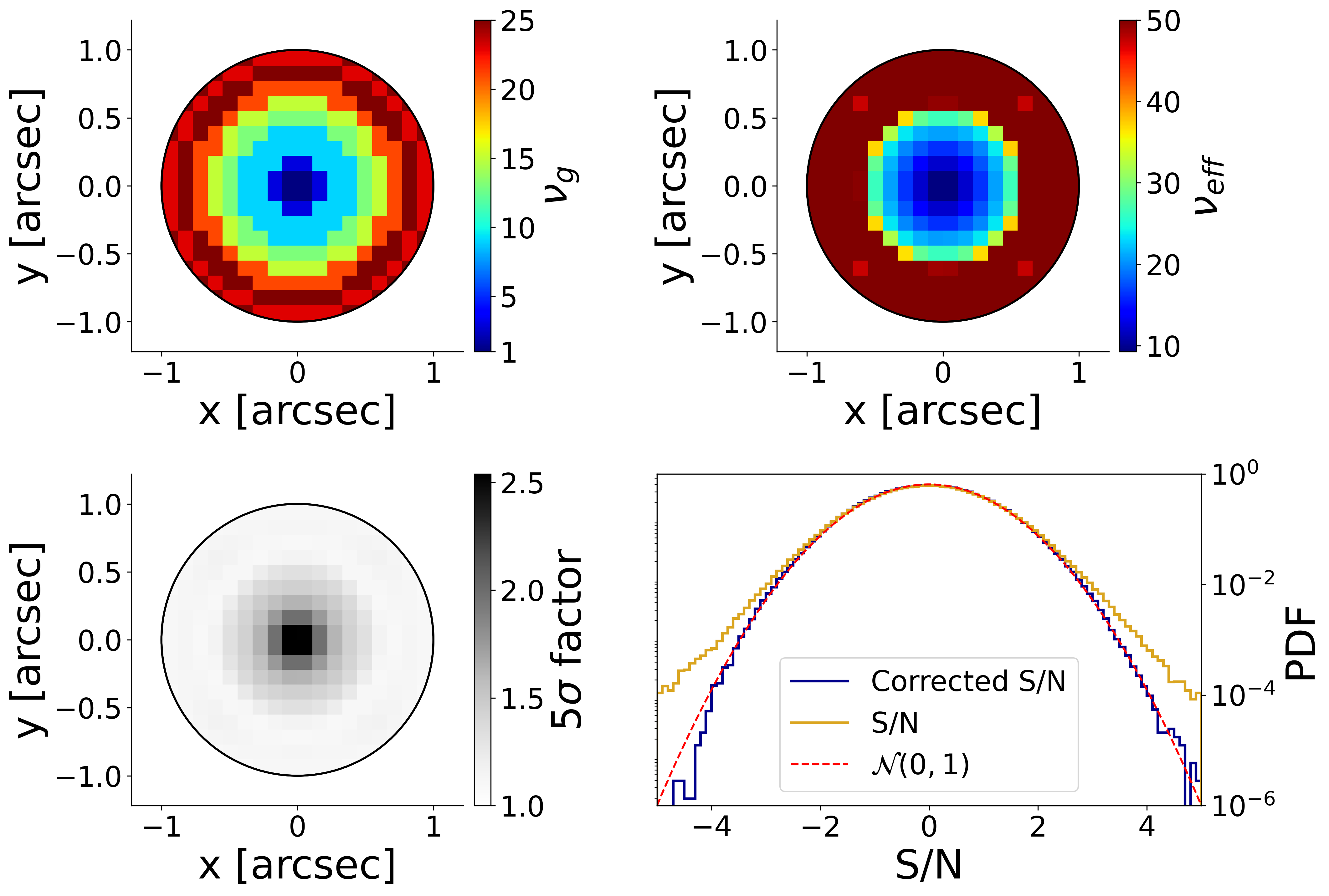}
    \caption{Small-sample statistics correction and empirical validation of the statistical framework for a symmetric image, with normally distributed residual pixels and centrally symmetric noise profiles. \textit{Top left}: the number of independent pixels in each mask ($N_g / 2 - 1$). \textit{Top right}: the effective number of degrees of freedom after cross-correlation with the kernel. \textit{Bottom left}: effect of small-sample statistics on $5 \sigma$ detection limits for the input noise map. \textit{Bottom Right}: uncorrected and corrected $S/N$ realizations below $1\arcsec$.}
    \label{fig:app:tsnr}
\end{figure}

As Eq.~\ref{eq:app:signal-chi2} is only an approximation, it needs to be validated empirically. We thus generate maps of normally distributed noise, using a centrally symmetric noise profile $\sigma = \sigma(\left|r\right|)$, and consider the distribution of the $S/N$ corrected for small-sample statistics at small separations given by:
\begin{equation}
    \mathrm{tS/N} = \Phi^{-1}\left(F_{t_\nu}(\vec{S}/\vec{N})\right)
\end{equation}
where $\Phi$ is the cumulative distribution function of a zero-mean unit-variance normal distribution and $F_{t_\nu}$ the cumulative distribution function of Student's t-distribution. Figure~\ref{fig:app:tsnr} proves the validity of the statistical framework under the hypothesis stated above, with the corrected $S/N$ effectively following a zero-mean unit-variance normal distribution.

% ----------------------- %
% !-- App. Throughput --! %
% ----------------------- %

\section{Attenuation by reference alignment and scaling}
\label{app:alignement}

Before subtracting a reference image from the science image, the reference image needs to be aligned to the science image and scaled. The presence of a companion at a small separation will bias the centering by attracting the reference PSF to it and will contribute to the total flux of the science image, which will bias the flux scaling as well. While this effect is negligible in standard high-contrast imaging, which typically relies on coronagraphs and probes separations $\ge 1\,\lambda / D$ outside the bright stellar core, it becomes significant for non-coronagraphic direct imaging down to $0.2\arcsec$, where a companion directly overlaps with the central PSF pixels that dominate the alignment and scaling fit.

For simplicity, we prove the formula for a one-dimensional image before generalizing it to two dimensions. We consider an image:
\begin{align*}
    I(x) = P_\star(x) + C \, P_C(x - x_C),
\end{align*}
\noindent
with $P_\star$ the stellar PSF, $P_C$ the companion PSF, $x_C$ the position of the companion and $C \ll 1$ the contrast between star and companion. Due to the brighter-fatter effect, we do not consider that the stellar PSF is identical to the companion PSF, as the stellar PSF might be slightly broader. However, we assume that the reference PSF is identical to the science PSF, which is correct if the brighter-fatter effect is mitigated to match between science and reference.

In order to align and scale the reference PSF to the science image, we minimize the loss:
\begin{align*}
    \mathcal{L}(\alpha, x_0) = \int_\mathbb{R} \left[
        I(x) - \alpha P_\star(x-x_0)
    \right]^2 \, dx
\end{align*}

\noindent
The true position of the reference PSF and its flux are absorbed into $\alpha$ and $x_0$ and hence we can consider that the reference star is aligned to the science star and already scaled to the correct flux.

We define the residuals $R(x) = I(x) - \hat{\alpha} P_\star(x-\hat{x}_0)$, with $\hat{\alpha}$ and $\hat{x}_0$ the scaling and shift that minimize the loss $\mathcal{L}$. Taking into account the symmetrization step (see Sect.~\ref{sec:mitigation} and Appendix~\ref{app:symmetry}), the algorithmic throughput of the alignment and scaling step is thus:
\begin{equation}
    \mathcal{T}(x_C) = \frac{
        \int_{\mathbb{R}} \frac{R(x) + R(-x)}{v(x)} K(x-x_C)\, dx
    }{
        C \, \mathcal{N}(x_C)
    },
\label{eq:app:throughput_def}
\end{equation}
where $K$ is the convolution kernel used to extract the signal estimator, $v$ is the inverse weight map (see Eq.~\ref{eq:signal}), and $\mathcal{N}(x_C)=\int_{\mathbb{R}}\frac{P_C(x-x_C)}{v(x)} K(x-x_C)\, dx$ is the unattenuated signal response to a unit-flux PSF. We define the auto-correlation function of the stellar PSF and the cross-correlation between the (uncalibrated) companion PSF and the stellar PSF:
\begin{align*}
    A(\tau) &= \int_\mathbb{R} P_\star(x) P_\star(x-\tau)\,dx\\
    B(\tau) &= \int_\mathbb{R} P_C(x) P_\star(x-\tau) \,dx
\end{align*}

\noindent
For the optimal shift $\hat{x}_0$ and scale $\hat{\alpha}$, the conditions $\left. \frac{\partial \mathcal{L}}{\partial \alpha}\right|_{\hat{\alpha}, \hat{x}_0} = 0$ and $\left. \frac{\partial \mathcal{L}}{\partial x_0}\right|_{\hat{\alpha}, \hat{x}_0} = 0$ yield:
\begin{align*}
    &\hat{\alpha}(\hat{x}_0) = \frac{
        A(\hat{x}_0) + C \, B(\hat{x}_0 - x_C)
    }{
        A(0)
    },\\
    &0 = A'(\hat{x}_0) + C \, B'(\hat{x}_0 - x_C),
\end{align*}
with $A'$ and $B'$ the derivatives of $A$ and $B$. Because $C \ll 1$, the shift bias $\hat{x}_0 = \mathcal{O}(C)$ is small compared to the characteristic PSF width $l$ ($|\hat{x}_0| \ll l$). Expanding $A'$ around $0$ and $B'$ around $-x_C$ to first order in $C$ gives:
\begin{align*}
    &A'(\hat{x}_0) = A'(0) + \hat{x}_0 A''(0) + \mathcal{O}(C^2),\\
    &C\,B'(\hat{x}_0 - x_C) = C\,B'(-x_C) + \mathcal{O}(C^2).
\end{align*}

\noindent
Because $A$ is an even function, $A'(0)=0$. Likewise, $A(\hat{x}_0) = A(0) + \mathcal{O}(C^2)$ and $C B(\hat{x}_0 - x_C) = C B(-x_C) + \mathcal{O}(C^2)$, so to first order in $C$ we obtain:
\begin{align*}
    &\hat{x}_0 \approx - \frac{C \, B'(-x_C)}{A''(0)},\\
    &\hat{\alpha} \approx \hat{\alpha}(0) = 1 + \frac{C \, B(-x_C)}{A(0)}
\end{align*}
The residual image can thus be expressed as:
\begin{equation}
    \begin{aligned}
        R(x) &= C \, P_C(x - x_C) + \left(P_\star(x)-  \hat{\alpha} P_\star(x-\hat{x}_0)\right)\\
                  &= C \, P_C(x-x_C) + \hat{x}_0P_\star'(x) + (1 - \hat{\alpha})P_\star(x)\\
                  &= C\left( P_C(x-x_C) - \frac{B'(-x_C)}{A''(0)}P_\star'(x) - \frac{B(-x_C)}{A(0)}P_\star(x)\right),
    \end{aligned}
\end{equation}
and, applying the symmetrization step:
\begin{equation}
    R(x) + R(-x) = C \left(
        P_C(x-x_C) + P_C(x+x_C) - 2\frac{B(-x_C)}{A(0)}P_\star(x)
    \right)
\end{equation}
assuming that $P_\star$ and $P_C$ are even functions (and hence $P'_\star$ is odd), which holds to zeroth order in wavefront error (see Eq.~\ref{eq:app:fft_sym}). Injecting this expression into Eq.~\ref{eq:app:throughput_def} yields
\begin{equation}
    \begin{aligned}
        \mathcal{T}(x_C) =& 1 + \Delta \mathcal{T}_\mathrm{sym}(x_C) - 2\Delta\mathcal{T}_\mathrm{scale}(x_C),
    \end{aligned}
    \label{eq:app:throughput_1d}
\end{equation}
where
\begin{equation}
    \begin{aligned}
        \Delta \mathcal{T}_\mathrm{sym}(x_C) &= \frac{1}{\mathcal{N}(x_C)} \int_{\mathbb{R}} \frac{P_C(x+x_C)}{v(x)} K(x-x_C)\,dx\\
        \Delta \mathcal{T}_\mathrm{scale}(x_C) &= \frac{B(-x_C)}{\mathcal{N}(x_C) A(0)} \int_{\mathbb{R}}\frac{P_\star(x)}{v(x)}K(x-x_C)\,dx
    \end{aligned}
\end{equation}

\noindent
We note that the contrast $C$ cancels out from the throughput, and that, thanks to the symmetrization step, the first-order attenuation due to the alignment step cancels out, leaving only the doubled flux-scaling attenuation and the constructive mirror term $\Delta \mathcal{T}_\mathrm{sym}$.

The generalization to two dimensions is obtained directly by replacing one-dimensional integrals with integrals over $\mathbb{R}^2$, derivatives with gradients, and central inversion $x \mapsto -x$ with $180^\circ$ rotation $\vec{r} \mapsto -\vec{r}$, yielding:
\begin{equation}
    \mathcal{T}(\vec{r}_C) = 1 + \Delta \mathcal{T}_\mathrm{sym}(\vec{r}_C) - 2\Delta\mathcal{T}_\mathrm{scale}(\vec{r}_C),
    \label{eq:app:throughput_2d}
\end{equation}
with
\begin{align}
    \Delta \mathcal{T}_\mathrm{sym}(\vec{r}_C) &= \frac{1}{\mathcal{N}(\vec{r}_C)} \iint_{\mathbb{R}^2} \frac{P_C(\vec{r}+\vec{r}_C)}{v(\vec{r})} K(\vec{r}-\vec{r}_C)\,d^2\vec{r},\\
    \Delta \mathcal{T}_\mathrm{scale}(\vec{r}_C) &= \frac{B(-\vec{r}_C)}{\mathcal{N}(\vec{r}_C) A(\vec{0})} \iint_{\mathbb{R}^2} \frac{P_\star(\vec{r})}{v(\vec{r})} K(\vec{r}-\vec{r}_C)\,d^2\vec{r},\\
    \mathcal{N}(\vec{r}_C) &= \iint_{\mathbb{R}^2} \frac{P_C(\vec{r}-\vec{r}_C)}{v(\vec{r})} K(\vec{r}-\vec{r}_C)\,d^2\vec{r},
\end{align}
where $A(\vec{\tau}) = \iint_{\mathbb{R}^2} P_\star(\vec{r}) P_\star(\vec{r}-\vec{\tau})\,d^2\vec{r}$ and $B(\vec{\tau}) = \iint_{\mathbb{R}^2} P_C(\vec{r}) P_\star(\vec{r}-\vec{\tau})\,d^2\vec{r}$.

\begin{figure}
    \centering
    \includegraphics[width=1\linewidth]{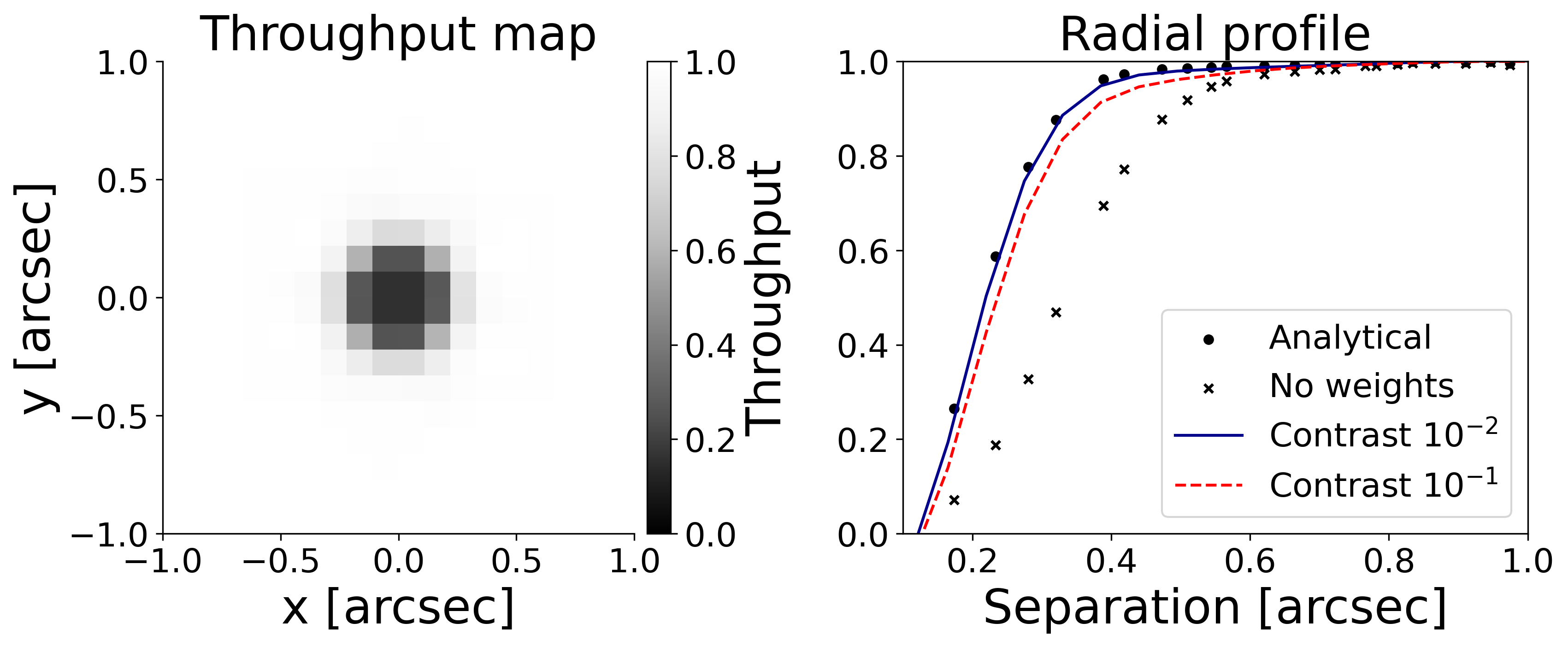}
    \caption{Algorithmic throughput of the reference alignment and scaling. \textit{Left}: the analytical throughput map applied on detection limits. \textit{Right}: Comparison between the throughput predicted by Eq.~\ref{eq:app:throughput_2d} and the throughput obtained from injection-recovery tests. \textit{No weights} corresponds to the analytical throughput map without inverse weights.}
    \label{fig:app:throughput}
\end{figure}

\begin{figure}
    \centering
    \includegraphics[width=1\linewidth]{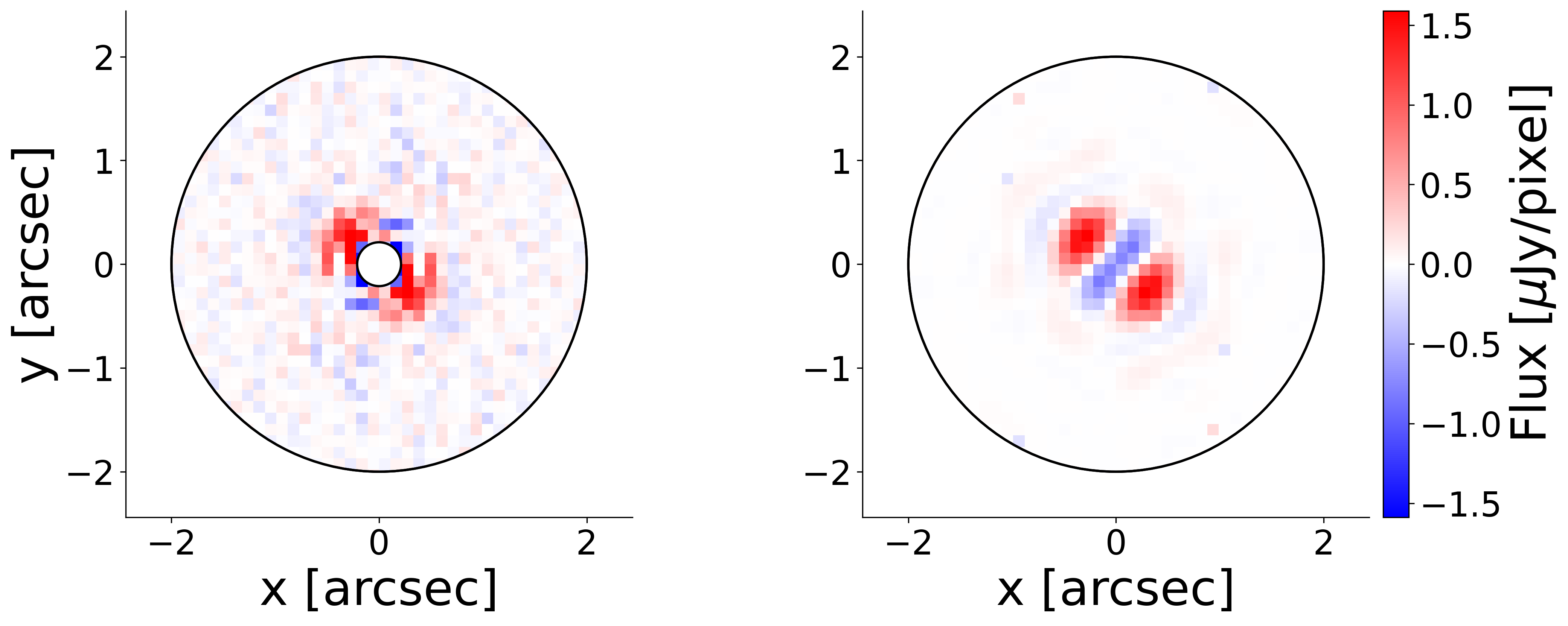}
    \caption{Effect of attenuation for a synthetic PSF injected at $0.2\arcsec$. The injected flux corresponds to a $5\,\mathrm{Gyr}$-old $23\,M_{\mathrm{Jup}}$ companion and is recovered at $6\sigma$. \textit{Left}: residuals with the injected companion. \textit{Right}: difference between residuals with and without the injection, illustrating the distortion of the injected PSF induced by the data-reduction pipeline. The PSF appears on both sides because of the speckle mitigation step (see Sect.~\ref{sec:mitigation}).}
    \label{fig:app:altpsf}
\end{figure}

We check the validity of Eq.~\ref{eq:app:throughput_2d} by applying the alignment, scaling, and symmetrization steps to science and reference observations generated from synthetic PSFs with \texttt{stpsf}, as shown in Fig.~\ref{fig:app:throughput}. At $10^{-2}$ contrast levels, which matches the highest detection limits considered here, the analytical and empirical throughputs match closely. For higher contrast levels, the first-order approximation in the analytical derivation breaks down, and the throughput is overestimated. We note that the inverse weight map reduces the attenuation, as the pixels most affected by scaling are the innermost ones (see Fig.~\ref{fig:app:altpsf}), which the inverse weight map down-weights.

% --------------------- %
% !-- App. Detector --! %
% --------------------- %

\section{In-depth analysis of detector noise}
\label{app:detnoise}

\begin{figure}
    \centering
    \includegraphics[width=\linewidth]{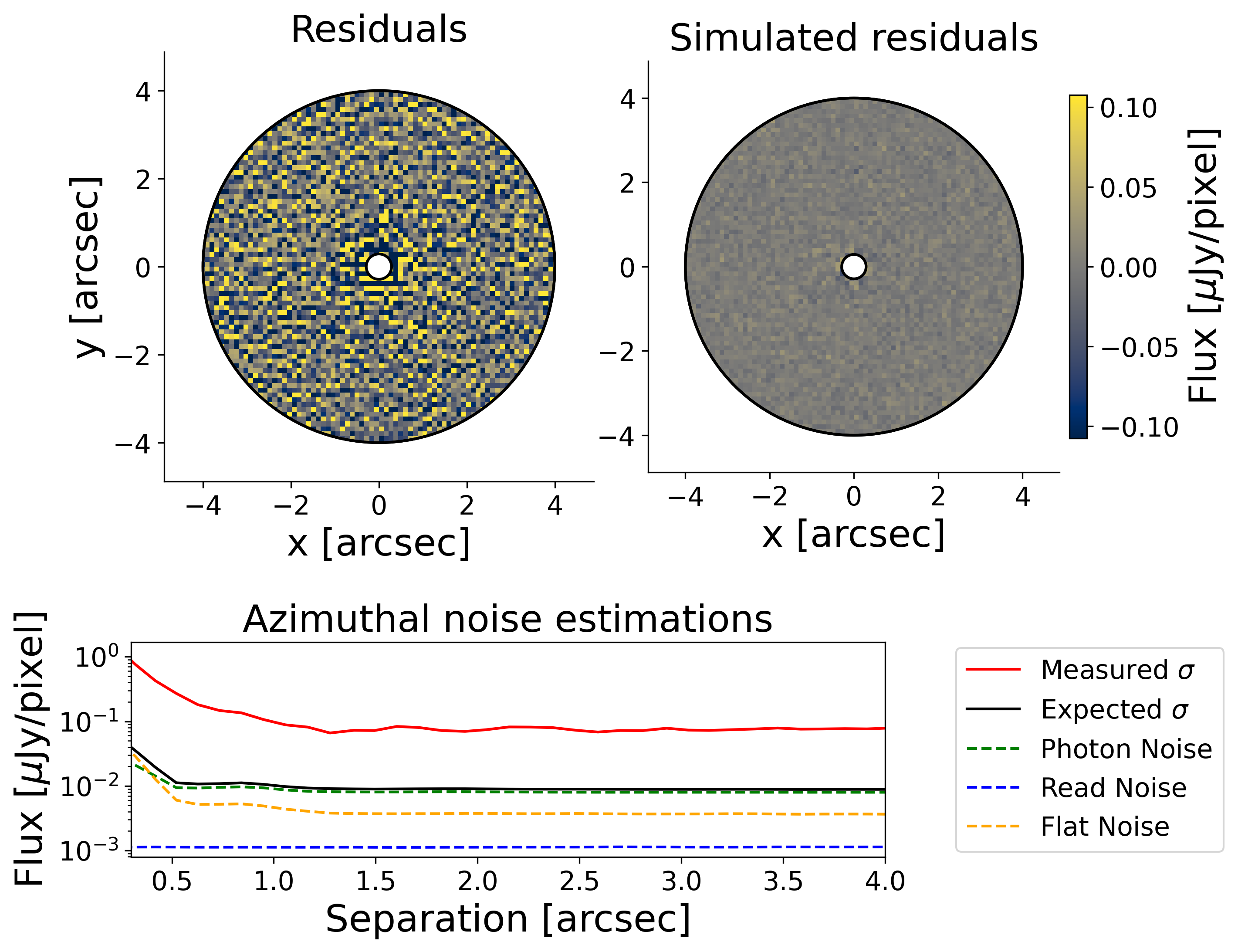}
    \caption{Comparison between observed and expected noise levels. \textit{Top left}: Observed residual noise map obtained from subtracting observation 10 (reference) from observation 16 (target). \textit{Top right}: Expected noise map predicted by the \texttt{jwst} exposure model. \textit{Bottom}: Radial noise profiles demonstrating that photon noise should dominate the background noise budget in this regime.}
    \label{fig:app:anomalous_noise_level}
\end{figure}

As introduced in Sect.~\ref{sec:res_detlims}, the noise level estimated from the data reduction residuals significantly exceeds the predictions of the Exposure Time Calculator and the standard \texttt{jwst} pipeline, as shown in Fig.~\ref{fig:app:anomalous_noise_level}. In this appendix, we investigate the origin of this discrepancy. For simplicity, we focus on observations 10 (\mbox{\object{LHS 1140}}) and 16 (\mbox{\object{TOI-1468}}) from the Hot Rocks survey (GO 3730) as the reference and target PSF observations, respectively. This pair is uniquely suited for this comparison because the two were executed only two days apart, minimizing optical path variations and ensuring an absence of significant wavefront drift.

This noise discrepancy is consistently observed across all targets in both the Hot Rocks and Rocky Worlds surveys, significantly degrading our achievable contrast and companion mass sensitivity. In terms of data quality for high-contrast imaging, the four-hour integration times in these time-series transit datasets are no better than a photon-noise-limited four-minute exposure. To evaluate the physical mechanism underlying this limitation, we perform several diagnostic tests detailed below.

\subsection{Investigating the temporal behavior of the detector}
\label{app:detnoise_temporal}

\begin{figure}
    \centering
    \includegraphics[width=1\linewidth]{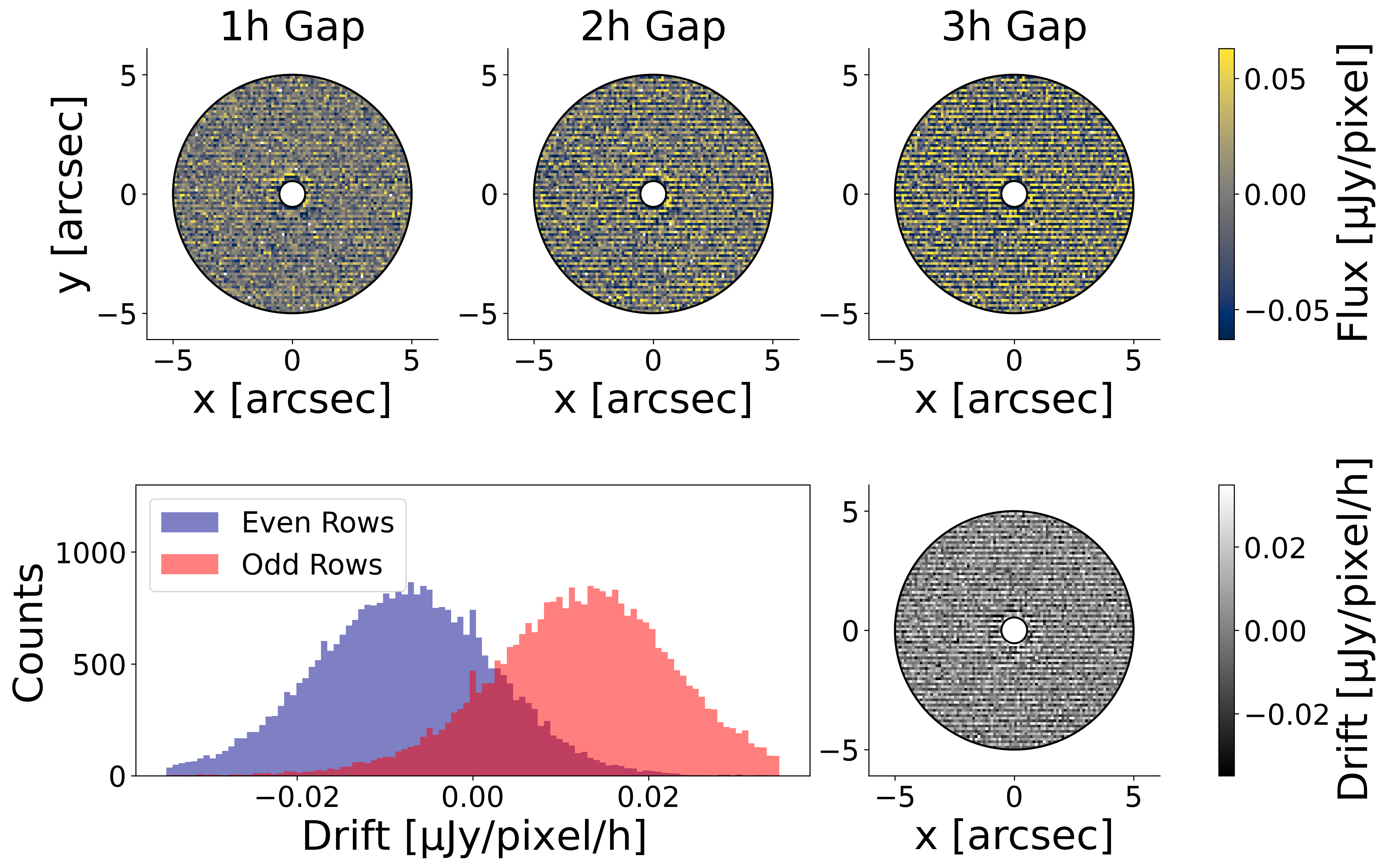}
    \caption{Temporal evolution of the MIRI detector. \textit{Top row}: Residual maps obtained by computing the difference between 51-minute integrated blocks whose initial frames are separated by 1, 2, and 3 hours. \textit{Bottom right}: Pixel-by-pixel linear drift rates fitted over time to quantify departure from the initial detector state. \textit{Bottom left}: distributions of drifts as a function of row parity.}
    \label{fig:app:detector-over-time}
\end{figure}

In the absence of bright astrophysical signals and under low photon flux, residuals effectively locally map the underlying detector response, or, more accurately, the difference between two detector states recorded two days apart. We hypothesize that the MIRI detector response evolves continuously over time, decorrelating from its baseline state on timescales of days. Given that each Hot Rocks observation spans approximately four hours, we examine whether this temporal evolution is detectable within a single execution sequence. As shown in Fig.~\ref{fig:app:detector-over-time}, the detector undergoes significant intra-observation drift and self-decorrelates over the course of a single visit, maintaining characteristic row-wise spatial patterns throughout this drift.

\begin{figure}
    \centering
    \includegraphics[width=1\linewidth]{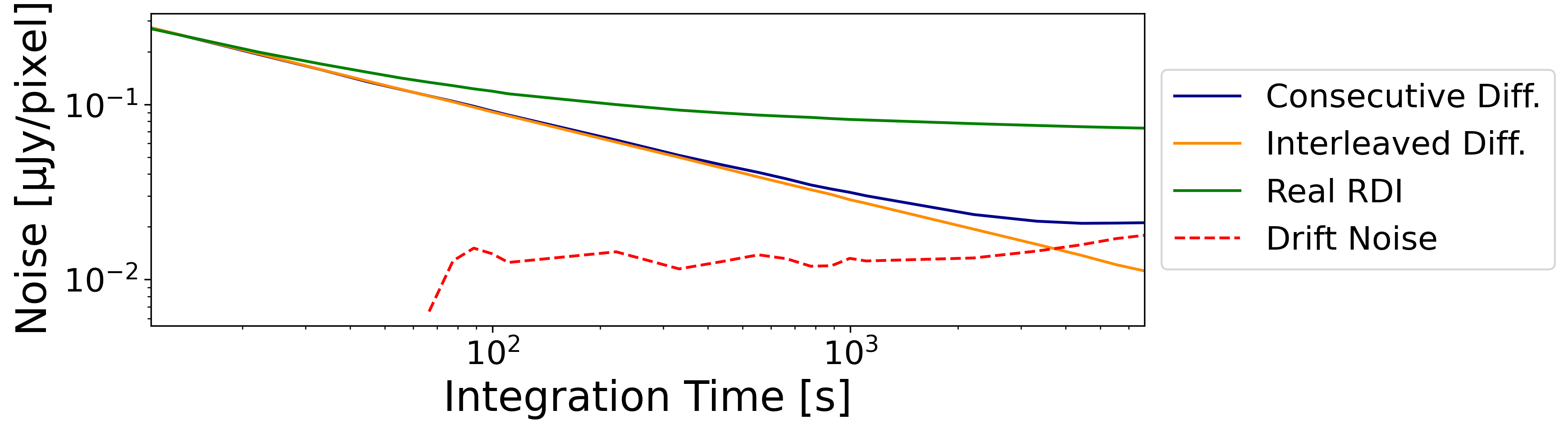}
    \caption{Noise level as a function of integration time. Noise levels for residuals between truncated sequences of \mbox{\object{LHS 1140}} and \mbox{\object{TOI-1468}} (\textit{Real RDI}) are shown in green. Residuals obtained by differencing two consecutive temporal blocks of integrations from \mbox{\object{TOI-1468}} (\textit{Consecutive Diff.}) are shown in blue. The photon-noise floor (\textit{Interleaved Diff.}, orange) is estimated by differencing two interleaved subsets of even and odd integrations, so that both halves span the same temporal baseline and cancel time-dependent detector drifts. The residual \textit{Drift Noise} (red) is defined as the quadrature difference between the blue and orange curves, and grows with increasing detector decorrelation.}
    \label{fig:app:noise-vs-int}
\end{figure}

To quantify the impact of this temporal drift, we measure the residual noise level as a function of integration time. Figure~\ref{fig:app:noise-vs-int} confirms the direct impact of detector decorrelation, which exhibits an accelerating, non-linear growth over time. The difference calculated across a baseline subset of \mbox{\object{TOI-1468}} integrations initially tracks the theoretical photon-noise limit, but subsequently increases due to the detector decorrelation shown in Fig.~\ref{fig:app:detector-over-time}.

It is important to note that this specific effect corresponds to an intra-observation drift (occurring within a single continuous exposure) rather than a drift between two separate epochs. Its magnitude is too small to account for the total noise discrepancy we observe. Instead, it serves as an indicator of a broader, more significant evolution of the detector state between different observations.

This underscores the need for a dedicated, contemporaneous background subtraction strategy for each science target. Relying on archival data for background subtraction is not feasible, at least until this detector drift effect is fully understood and can be deterministically reproduced.

\subsection{Evaluating background observation strategies for future transit surveys}
\label{app:detnoise_strats}

Based on the evidence that the additional noise seen in the Hot Rocks and Rocky Worlds observations is likely a consequence of detector state drifts, we explore potential mitigation strategies. In standard high-contrast imaging programs, the impact of such drifts is typically mitigated by subtracting contemporaneous background data, obtained either via dedicated background exposures or spatial dithering. Consequently, incorporating background observations alongside future time-series transit programs could significantly improve the utility of the data for high-contrast imaging. In this section, we investigate the expected sensitivity gains as a function of background exposure time.

We simulate this observing strategy using the \mbox{\object{LHS 1140}} and \mbox{\object{TOI-1468}} datasets by extracting the central two hours of the exposures to represent the main target observations. The remaining data, roughly one hour before and one hour after the central core, are repurposed to define the background observations. In these simulated background frames, the stellar PSF is still present at the center. Therefore, this test cannot be used to infer the behavior and subtraction performance of the detector within the stellar PSF; the present results are strictly valid only in the background-limited regime at larger separations. Furthermore, retaining only two hours of integration out of a four-hour baseline is a realistic, rather than overly conservative, approach: in practice, most of the later integrations would likely need to be discarded regardless, as the theoretical gains in photon noise reduction are eventually overtaken by the systematic noise introduced by detector drift.

\begin{figure}
    \centering
    \includegraphics[width=1\linewidth]{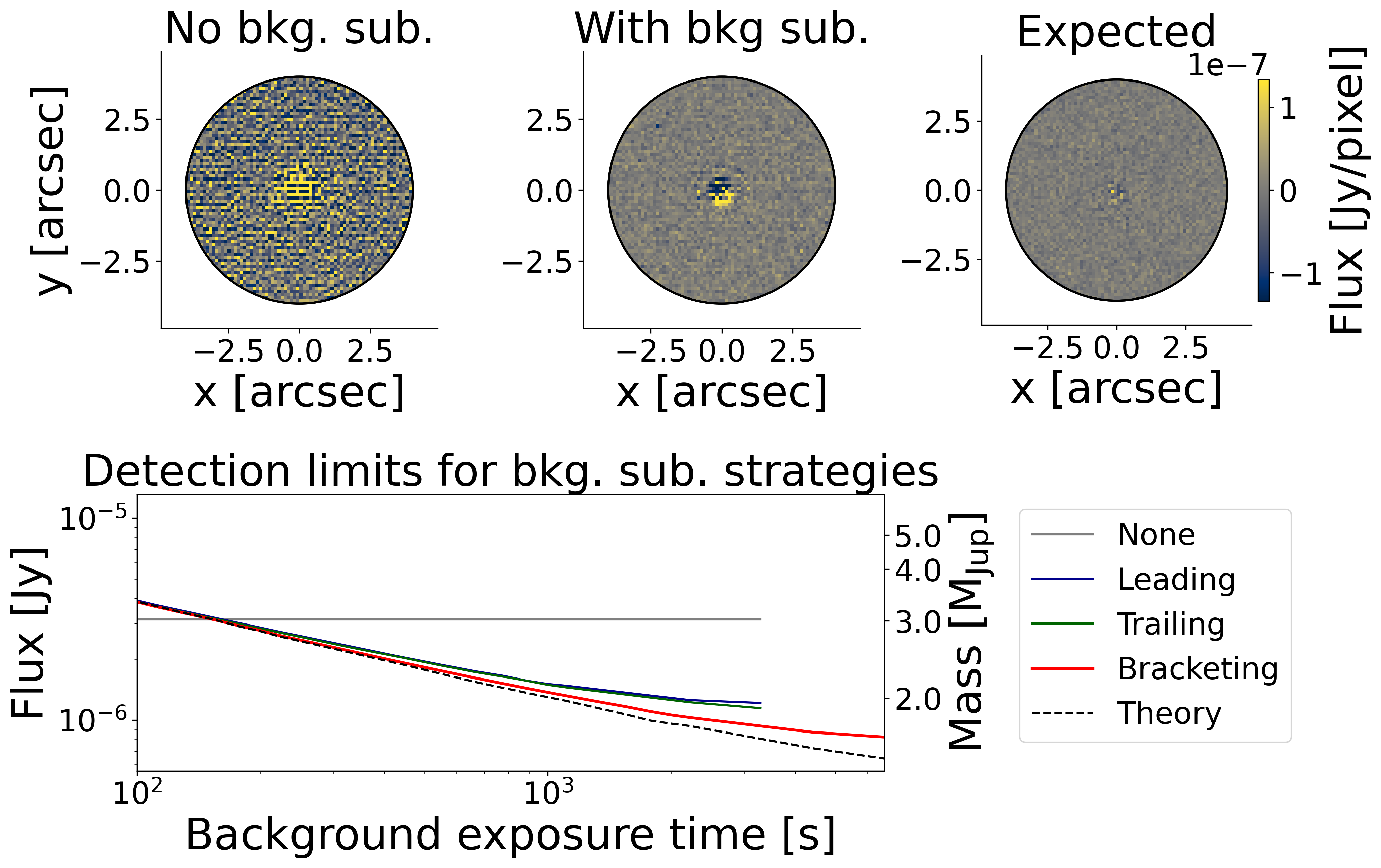}
    \caption{Detection limits for background subtraction strategies using two-hour target exposures. \textit{Top row}: Residual maps obtained with and without subtraction of a two-hour bracketing background observation for both the target and the reference, and comparison to the expected noise level. \textit{Bottom row}: detection limits as a function of background exposure time for leading (before), trailing (after), and bracketing (before and after) background strategies. Corresponding mass detection limits are obtained for a $5\,\mathrm{Gyr}$ system at $15\,\mathrm{pc}$, derived using the exoplanet atmosphere-interior evolutionary models of \citet{wilkinson2026}.}
    \label{fig:app:bkg-strat}
\end{figure}

The detection limits as a function of exposure time and background observational strategy are shown in Fig.~\ref{fig:app:bkg-strat}. As expected, the inclusion of a background observation should offer an improvement in sensitivity, yielding up to a factor of three in flux contrast. However, this gain begins to plateau after approximately one hour of background observation, at which point the detector drift starts to dominate the photon noise. A bracketing background strategy (taking exposures both before and after the main target) provides the best performance by minimizing the temporal baseline, and therefore the drift, between the science and background frames. By extension, this highlights the inherent advantage of spatially dithered observations, where the background is sampled simultaneously with the actual observation.

The potential sensitivity gains at close separations, inside the core of the stellar PSF, remain uncertain. A dedicated background observation only captures the behavior of pixels exposed to relatively low photon fluxes, far from the saturation limit. This low-flux calibration may not accurately correct the behavior of highly illuminated pixels closer to the PSF core. Unfortunately, the close-in substellar companions to which \textit{Gaia} astrometry is most sensitive correspond precisely to this highly illuminated region.

\end{document}